%% file: main.tex
\documentclass[11pt,letterpaper]{article}
\usepackage{graphicx} % Required for inserting images
\usepackage[final]{auxlib}
\usepackage{microtype}
\usepackage{booktabs}
\usepackage{array}
\usepackage{needspace}
\usepackage{tikz}
\usetikzlibrary{arrows.meta,positioning,shapes.geometric,calc}
\allowdisplaybreaks[1]
\pdfoutput=1

\makeatletter
\renewcommand{\theHALG@line}{\thealgorithm.\arabic{ALG@line}}
\makeatother

\crefname{appendix}{Appendix}{Appendices}
\Crefname{appendix}{Appendix}{Appendices}

\definecolor{slatebg}{HTML}{F5F7FA}
\definecolor{slateborder}{HTML}{4A607A}
\definecolor{accentblue}{HTML}{2B5B84}
\definecolor{accentteal}{HTML}{1F6E6C}
\definecolor{tealbg}{HTML}{EBF5F5}

\newcommand{\eps}{\varepsilon}

\numberwithin{equation}{section}

\crefname{algorithm}{Algorithm}{Algorithms}
\Crefname{algorithm}{Algorithm}{Algorithms}
\DeclareMathOperator{\Cov}{Cov}
\newcommand{\LP}{\mathrm{LP}}
\algrenewcommand\algorithmiccomment[1]{\hfill{\small$\triangleright$~\textit{#1}}}
\DeclareMathOperator{\cost}{cost}
\newcommand{\Pois}{\mathrm{Pois}}
\newcommand{\Exp}{\mathrm{Exp}}
\newcommand{\ind}[1]{\mathbf{1}\{#1\}}

\newcommand{\Ibar}{\overline{\mathcal I}}
\newcommand{\gcov}{g_{\mathrm{cov}}}
\newcommand{\calI}{\mathcal I}
\newcommand{\calC}{\mathcal C}
\newcommand{\calB}{\mathcal B}
\DeclareRobustCommand{\fullref}[2]{\Cref{#1}}
\input{fig-style}

\title{A Tight 4-Approximation for Generalized Min-Sum Set Cover\\
via Bidirectional Kernel Rounding%
}

\hypersetup{
  pdftitle={A Tight 4-Approximation for Generalized Min-Sum Set Cover via Bidirectional Kernel Rounding}
}
\author{%
  Xiaoyu Sheng$^{\dagger}$,
  Chenyang Xu$^{\ddagger}$,
  and Ruilong Zhang$^{\dagger}$\\[7pt]
  \parbox[t]{0.95\textwidth}{%
    \centering
    \fontsize{10.95}{13.5}\selectfont
    $^{\dagger}$\,Department of Computer Science,
    City University of Hong Kong (Dongguan)\\
    $^{\ddagger}$\,Software Engineering Institute,
    East China Normal University\\
    \fontsize{10}{13.5}\selectfont
    \texttt{xiaoyu.sheng@cityu-dg.edu.cn},~%
    \texttt{cyxu@sei.ecnu.edu.cn},~%
    \texttt{ruilong.zhang@cityu-dg.edu.cn}%
  }%
}
\date{}

\begin{document}

\begingroup
\renewcommand{\arraystretch}{1}
\maketitle
\endgroup

\begin{abstract}
\input{00-abstract}

\end{abstract}
\clearpage
\setcounter{tocdepth}{2}
\begingroup
% Keep appendix entries linked to the appendix, including their cross-references.
\let\contentscref\cref
\renewcommand{\cref}[1]{\contentscref*{#1}}
\let\contentsCref\Cref
\renewcommand{\Cref}[1]{\contentsCref*{#1}}
\tableofcontents
\endgroup
\setcounter{tocdepth}{3}
\clearpage

\input{10-intro}
\input{20-techniques}
\input{30-rounding}
\input{40-guarantee}
\input{50-Section-5}
\input{70-conclusion}

\clearpage
\phantomsection
\addcontentsline{toc}{section}{References}
\bibliographystyle{alpha}
\bibliography{main}

\clearpage

\appendix
\addtocontents{toc}{\protect\setcounter{tocdepth}{1}}
\crefalias{section}{appendix}
\crefalias{subsection}{appendix}
\input{99-appendix}

\end{document}

%% file: fig-style.tex
\definecolor{axisink}{HTML}{4D565D}
\definecolor{ocean}{HTML}{207A78}
\definecolor{cedar}{HTML}{207A78}
\definecolor{ember}{HTML}{7C304B}
\definecolor{guide}{HTML}{98A6AB}
\tikzset{
  bkrplot/.style={font=\small,>=Stealth,line cap=round,line join=round},
  ax/.style={draw=axisink,line width=.45pt,-{Stealth[length=4.4pt,width=3.4pt]}},
  helper/.style={draw=guide,densely dotted,line width=.5pt},
  data/.style={line width=1.0pt},
  base/.style={data,axisink,dash pattern=on 3.5pt off 2.5pt},
  leader/.style={line width=.45pt},
  guidearrow/.style={axisink,line width=.52pt,-{Stealth[length=4.5pt,width=3.4pt]}},
  lab/.style={inner sep=1.4pt},
  ttick/.style={axisink,inner sep=2pt}
}

%% file: 00-abstract.tex
We give a deterministic 4-approximation algorithm for generalized min-sum set cover (GMSSC), the
problem of ordering the vertices of a hypergraph to minimize the weighted sum of cover times, where
each hyperedge $e$ is covered by its $k_e$-th vertex. This matches the NP-hardness of
$(4-\varepsilon)$-approximation proved by Feige, Lov\'asz and Tetali for min-sum set cover (the case
$k_e=1$), and improves upon the 4.642-approximation of Bansal, Batra, Farhadi and Tetali (SODA 2021)
and the 4.509-approximation of Bhangale and Zhang (ICALP 2026).

The rounding algorithm is based on the classical knapsack-cover LP proposed by~Bansal, Gupta, and Krishnaswamy~[SODA 2010].
The main new technical ingredient is \emph{bidirectional kernel rounding} (BKR). Both earlier results use a
linear harmonic kernel that accumulates the past LP assignments of a vertex into its scheduling
probability. BKR pairs this
backward-looking kernel with a forward-looking kernel that measures
the cost of bringing its remaining assignments forward, and combines
the two nonlinearly. The future assignments determine how much
accumulated mass is enough to schedule the vertex with certainty.
This finally leads to a 4-approximation for the problem.

%% file: 10-intro.tex
\section{Introduction}\label{sec:intro}

In \emph{generalized min-sum set cover} (GMSSC) we are given a hypergraph $H=(V,E)$. Each hyperedge $e$ has a
weight $w_e\ge 0$ and a covering requirement $k_e\in\{1,\ldots,|e|\}$.
An ordering $\sigma$ of the vertices covers $e$ at the position of its
$k_e$-th vertex. Writing $\Cov_\sigma(e)$ for this position, we seek an
ordering that minimizes $\cost(\sigma)=\sum_{e\in E} w_e\Cov_\sigma(e)$.
Azar, Gamzu and Yin~\cite{AGY09} introduced GMSSC to model the ordering of
search results for users with different interests. For a given query, a
user wants to see $k_e$ results from a set $e$ of relevant results. The
cover time of $e$ is the number of results the user inspects, and $w_e$
is the frequency of this request.

When all requirements are one, this is \emph{min-sum set cover} (MSSC).
The greedy algorithm that repeatedly chooses a vertex covering the largest
weight of uncovered hyperedges is a $4$-approximation~\cite{BBHST98,FLT04}.
Feige, Lov\'asz and Tetali~\cite{FLT04} showed that a $(4-\eps)$-approximation
is NP-hard for every fixed $\eps>0$. For larger requirements, a vertex can
bring many hyperedges closer to completion without covering any of them.
This makes the problem harder to approximate.

Azar, Gamzu and Yin~\cite{AGY09} gave a logarithmic approximation for the problem. 
Bansal, Gupta and Krishnaswamy~\cite{BGK10} obtained the first constant
factor, $485$, by strengthening the time-indexed LP with the knapsack-cover
inequalities of Carr et al.~\cite{CFLP00}. Skutella and Williamson~\cite{SW11}
improved the factor to $28$ using $\alpha$-points, and Im, Sviridenko and
van der Zwaan~\cite{ISZ14} to $12.4$ via a preemptive relaxation and configuration LP techniques.
Bansal, Batra, Farhadi and Tetali~\cite{BBFT21} introduced
\emph{kernel rounding} and obtained a factor of $4$ for MSSC and $4.642$
for GMSSC. Bhangale and Zhang~\cite{BZ26} sharpened the analysis of the
same rounding algorithm for GMSSC to $4.509$.

\subsection{Our results}

\begin{theorem}\label{thm:main}
There is a deterministic, strongly polynomial $4$-approximation algorithm
for weighted GMSSC. More precisely, given a feasible solution of value
$\LP$ to the knapsack-cover relaxation, the algorithm finds an ordering
of cost at most $4\,\LP-\tfrac12\sum_{e\in E}w_e$.
\end{theorem}

Even for MSSC, the factor of four is best possible unless
$\mathrm P=\mathrm{NP}$~\cite{FLT04}. We use the standard
knapsack-cover relaxation~\cite{BGK10,BBFT21}, whose integrality
gap is also four (see \Cref{app:gap}).
Our rounding scheme, which we call \emph{bidirectional kernel rounding}
(BKR), uses two linear kernels. The first accumulates mass from a
vertex's past LP assignments. The second measures the cost of bringing
its remaining assignments forward. We combine their outputs nonlinearly
by using this cost to determine how much accumulated mass suffices to
schedule the vertex with certainty. The next theorem explains why this
distinction matters.

\begin{theorem}[Informal, see \Cref{thm:linear}]\label{thm:linear-informal}
Suppose we round an optimal solution to this LP using independent
uniform $\alpha$-points and break ties uniformly at random.
No nonnegative linear kernel common to all vertices guarantees
a factor below $4.0325$.
\end{theorem}

\subsection{Our approach}\label{sec:approach}

We build on the kernel rounding scheme of Bansal et al.~\cite{BBFT21}.
Let $x_{v,t}$ be the fraction of vertex $v$ assigned to slot $t$ by the LP.
Their scheme applies the same kernel to the fractional assignment of each
vertex, $z_{v,t}=\sum_j K(t,j)x_{v,j}$, and draws $\alpha_v$ uniformly
from $(0,1)$, independently for each vertex. The tentative time of $v$ is
the first slot $t$ at which $\sum_{j\le t}z_{v,j}\ge\alpha_v$.
The vertices are then ordered by their tentative times. Under the harmonic kernel $K(t,j)=\beta/t$ for $j\le t$ and zero otherwise,
a unit assigned at $j$ accumulates roughly $s=\beta\log(t/j)$ units of mass
by time $t$. In this logarithmic time scale, each fraction contributes
at a constant rate equal to its size. To see how well the harmonic kernel works for requirement one,
suppose the LP covers a hyperedge by assigning a fraction $1/m$
of each of its $m$ vertices at time zero, with the remaining
assignments arbitrarily far in the future. By time $s<m$, each
vertex is scheduled independently with probability $s/m$.
The probability that the hyperedge is still uncovered is
therefore $(1-s/m)^m$, which tends to $e^{-s}$ as $m$ grows.
In the limit, the waiting time is exponential with mean one.

\paragraph{The limitations of linear kernels.}
Now add a vertex $a$ that the LP assigns in full at time zero
and raise the covering requirement to two. By time $s$ (still on the logarithmic time scale), vertex $a$ is
scheduled with probability $\min\{s,1\}$ and the number of small vertices
scheduled converges in distribution to $\Pois(s)$. The probability of
leaving the hyperedge uncovered tends to $e^{-s} + (1-s)_+\,s e^{-s}.$
The first term accounts for seeing no small vertex. The second accounts
for seeing exactly one and still waiting for $a$. It raises the expected
waiting time from $1$ to $3/e$. Scheduling $a$ immediately removes this term. Moreover, $a$ may
belong to many such hyperedges, each with its own disjoint set
of small vertices. Advancing $a$ would benefit all of them,
whereas advancing the small vertices as well could delay the
coverage of many other hyperedges.

Can a different linear kernel make $a$ certain sooner without
also advancing the small vertices? Suppose each small vertex $v$
receives its fraction in the same proportions as $a$, so
$x_{a,j}\le m x_{v,j}$ in every slot. A common nonnegative
linear kernel preserves this inequality. Thus, by the time $a$
is certain, each small vertex must be scheduled with probability
at least $1/m$. This is the obstruction behind
\Cref{thm:linear-informal}.

For a partially assigned vertex, past assignments alone
may not tell us how long to wait. Two vertices may have
identical assignments up to the present, but the LP may
finish one in the next slot and postpone the rest of the
other for a long time. Bringing the first vertex forward
should cost much less.

\paragraph{Bidirectional kernel rounding.}
As in the harmonic scheme above, a backward-looking kernel gives
the mass $A_v(s)$ accumulated by $v$ up to time $s$. A second, forward-looking kernel gives a normalized measure
$B_v(s)$ of the extra LP cost of bringing all remaining
assignments of $v$ forward to time $s$.
The less it costs to bring these assignments forward, the less
mass we should require to schedule $v$ with certainty.
We therefore use $g(B_v(s))$ as a threshold on the accumulated
mass, where $g$ is nondecreasing and $g(0)=0$. We set
\[
  \tau_v=\inf\bigl\{s: A_v(s)\ge\min\{\alpha_v,\,g(B_v(s))\}\bigr\},
\]
The vertex follows the ordinary
$\alpha$-point rule until $A_v$ reaches $g(B_v)$. At this \emph{deadline}
we schedule $v$ if it has not been scheduled already.

In our example, $B_a=0$ as soon as $a$ is fully assigned.
We can thus make $a$ certain while each small vertex still
has scheduling probability zero. As we saw above, a common
nonnegative linear kernel cannot achieve this separation,
even if it is allowed to use future LP assignments.
BKR uses the future to set a threshold for the past.
It is this nonlinear comparison that lets us separate $a$
from the small vertices.

\subsection{Overview of the analysis}\label{sec:overview}

The example above illustrates the benefit of giving a vertex an early
deadline. Moving it forward, however, may delay the coverage of other
hyperedges. Our choice of $g$ balances these two effects.

Previous analyses of the harmonic kernel use the bound of $\beta$ on
the total mass added in each slot to relate tentative times to positions.
With deadlines, many vertices may become certain at once.
We instead charge the cost of the ordering to the vertices.
If a hyperedge $e$ is covered in position $j$, we charge $w_e$ to
each of the first $j$ vertices. Thus the total charge to a vertex
is precisely the weight of all hyperedges still uncovered just
before it is scheduled. In the LP, each hyperedge contributes its weight in proportion
to the fraction still uncovered. When this remaining weight
is $q$, we charge $xq$ for assigning a fraction $x$ of a vertex. We therefore use $1/q$ in place of the slot index and work in
logarithmic time $s=-2\log q$. As before, each fraction accumulates
mass at a constant rate equal to its size. This choice of time scale also explains the forward kernel.
An assignment $y$ units of time ahead costs the LP only $e^{-y/2}$
times as much as an assignment now. Bringing it forward thus costs
an extra $1-e^{-y/2}$ per unit of mass, relative to the current cost.
Summing over the future assignments of $v$ gives $B_v$.

Let $U(s)$ denote the expected weight still uncovered just before
tentative time $s$. Our charging argument reduces the factor-four
guarantee to showing that $\E[U(\tau_v)]$ is at most four times
the LP cost of $v$, for every vertex $v$
(\Cref{lem:vertexcost,lem:labels}).
The threshold $g$ affects this bound in two ways. It determines
how early $v$ is scheduled and how quickly the hyperedges are
covered. We first study the cost of scheduling $v$ for a fixed
curve $U$ (\emph{global cost}), and then bound $U$ itself by
analyzing one hyperedge at a time (\emph{local coverage}).
\paragraph{Global cost.}
For a fixed curve $U$, since $U$ is nonincreasing,
raising $g$ can only delay the tentative time of a vertex and
thus decrease its expected charge. The global cost condition
therefore favors larger $g$. The LP may spread the mass of a vertex over many different times.
We show that to bound the ratio of its expected charge to its LP
cost, it suffices to consider a simple extremal case
(\Cref{lem:column}). Suppose that a fraction $p$ of vertex $v$ arrives at time $H-t$,
where $H$ is its deadline, and the rest arrives arbitrarily late.
From $H-t$ to $H$, the vertex accumulates mass at rate $p$.
In the limit, $B_v(H)=1-p$, so the deadline condition gives
$pt=g(1-p)$. The vertex is therefore scheduled with density $p$
before its deadline and with the remaining probability $1-pt$
at the deadline itself. Its expected charge is
\[
\E[U(\tau_v)]=  p\int_{H-t}^{H}U(s)\,ds+(1-pt)U(H).
\]
To see where the factor of four comes from, consider the
requirement-one example of \Cref{sec:approach}, where the
waiting time is exponential with mean one. Under this benchmark,
temporarily ignoring the deadline and letting the density $p$
continue indefinitely gives a charge of at most
$\beta^2/(\beta-1)$ times the LP cost of $v$ on the time scale
$s=-\beta\log q$ (\Cref{sec:backward}). This bound is minimized
at $\beta=2$, where it equals four, leaving no room for an
additional charge at the deadline.
With the deadline in place, the integral stops at $H$, saving
the contribution that the density $p$ would otherwise make
after $H$. For general hyperedges, we bound both the area
under $U$ from $H-t$ to $H$ and the value $U(H)$ to show
that this saving covers the deadline charge $(1-pt)U(H)$.

\paragraph{Local coverage.}
We now turn to the curve $U$ itself. Raising $g$ can delay
the vertices that cover a hyperedge and hence increase $U$.
Since $U$ is a weighted sum of uncovered probabilities,
it suffices to bound, for each hyperedge, the expected time
it remains uncovered during $[H-t,H]$ and the probability
that it is still uncovered just before $H$.

\emph{Comparing expected waiting times.}
A natural way to obtain both bounds at once is to seek the
same exponential bound on the uncovered probability for
larger requirements. This fails even for requirement two. In the example of \Cref{sec:approach}, making $a$ certain leaves
a waiting time that is exponential with mean one in the limit.
Suppose instead that both units of LP mass are spread evenly over
$m$ vertices, with the remaining assignments arbitrarily far in
the future. There is now no full vertex to advance. The number of
vertices scheduled by time $s$ converges in distribution to
$\Pois(2s)$, so the probability of seeing fewer than two tends to
$(1+2s)e^{-2s}$. This exceeds $e^{-s}$ for small positive $s$.
Yet for every $c\ge0$, the expected time spent waiting after $c$
is no greater than in the first example,
\begin{equation}\label{eq:intro-area}
  \int_c^\infty (1+2s)e^{-2s}\,ds
  =(1+c)e^{-2c}\le e^{-c}=\int_c^\infty e^{-s}\,ds .
\end{equation}
The excess at small times is offset by the faster decay
later (\Cref{fig:areas}). In the general case, we bound the
expected time a hyperedge remains uncovered over a finite
interval by the area under the remaining tail of the
exponential benchmark.
For the endpoint $U(H)$, a weaker pointwise bound suffices.
Since the tentative times are independent, we can bound
the probability that fewer than $k_e$ vertices of $e$ are
scheduled before $H$ using a lower-tail bound for a sum of
independent Bernoulli variables.

\input{fig-areas}
\emph{Handling deadlines.}
The more delicate task is to extend the area comparison
above to general hyperedges.
In the requirement-two example above, vertices arrive at
rate two in the limiting Poisson process, so the expected
remaining waiting time is half the expected number of
vertices still missing. This suggests using the latter
as a potential. When the LP covers the hyperedge gradually,
however, this quantity may decrease too slowly. We therefore correct it for the LP mass
yet to arrive. Between deadlines, the drop in the resulting
potential bounds the expected time spent waiting. The difficulty is that the vertices of a hyperedge may reach
their own deadlines between $H-t$ and $H$. Each such vertex
becomes certain, reducing the residual requirement by one.
In exchange, we lose the contribution its future assignments
could have made. We track these contributions separately, so
that at each deadline the drop in the potential need only pay
for the contribution of the vertex that becomes certain.

Here the forward kernel plays a second role. Let $f(s)$ be the
expected time the hyperedge remains uncovered between $s$ and $H$.
On the interval relevant to the deadline comparison, a drift
argument gives $f(s+y)\le e^{-y/2}f(s)$ for $0\le y\le H-s$.
Thus an assignment $y$ units ahead is discounted by the same
factor that appears in the forward kernel. We use this bound
to show that the gain from making a vertex certain covers the
loss of its future contribution provided its deadline is early
enough. This gives the upper bound on $g$ needed for local
coverage (\Cref{lem:cover}).

\paragraph{Choosing the threshold.} 
Global cost favors later deadlines, while local coverage
limits how long we can wait. The simplest choice $g(b)=b$
satisfies the local coverage condition but leaves too much
probability at the deadline for our global cost bound.
We therefore seek to raise $g$ as far as local coverage permits. The upper bound on $g$ has two branches, corresponding to a
hyperedge missing exactly one vertex or at least two. They
meet at $(1/2,3/4)$. Among piecewise linear thresholds with
a single breakpoint at $b=1/2$, the largest one satisfying
the local coverage condition is $g(b)=\min\left\{\frac32 b,\frac{1+b}{2}\right\}.$
We show that this choice also satisfies the global cost
condition, giving a factor of four (\Cref{thm:bkr}).

\subsection{Related work}

At the other extreme from MSSC, $k_e=|e|$ gives minimum latency set
cover~\cite{HL05}, which is equivalent to minimizing the weighted sum of
completion times on a single machine under precedence constraints.
This problem admits several $2$-approximations~\cite{HSSW97,CM99,MQW03},
and $2-\eps$ is hard under a variant of the Unique Games Conjecture~\cite{BK09}.
Happach and Schulz~\cite{HS24} gave a $4$-approximation for GMSSC with
$k_e=\max\{1,|e|-1\}$. For min-sum vertex cover, the case of MSSC in
which every hyperedge has size two, Bansal et al.~\cite{BBFT21} gave a $16/9$-approximation
matching the integrality gap of the natural relaxation.

GMSSC is a special case of submodular ranking, for which Azar and
Gamzu~\cite{AG11} gave a logarithmic approximation that is best possible
up to constants. Im, Nagarajan and van der Zwaan~\cite{INZ16} studied the
further generalization with metric switching costs. Munagala et
al.~\cite{MBMW05} extended the factor of four for MSSC to vertices with
costs, and Happach, Hellerstein and Lidbetter~\cite{HHL22} gave a general
framework for greedy algorithms for min-sum ordering problems. Online
versions were studied by Fotakis et al.~\cite{FKKSV20}. Rounding by
$\alpha$-points originates in the scheduling literature~\cite{HSSW97,GQSSW02}.

\paragraph{Organization.}
\Cref{sec:prelim,sec:algorithm} give the LP and the algorithm.
\Cref{sec:guarantee} proves the guarantee assuming a bound on cover times.
\Cref{sec:single} establishes this bound and \cref{app:deterministic}
gives the deterministic implementation.

%% file: fig-areas.tex
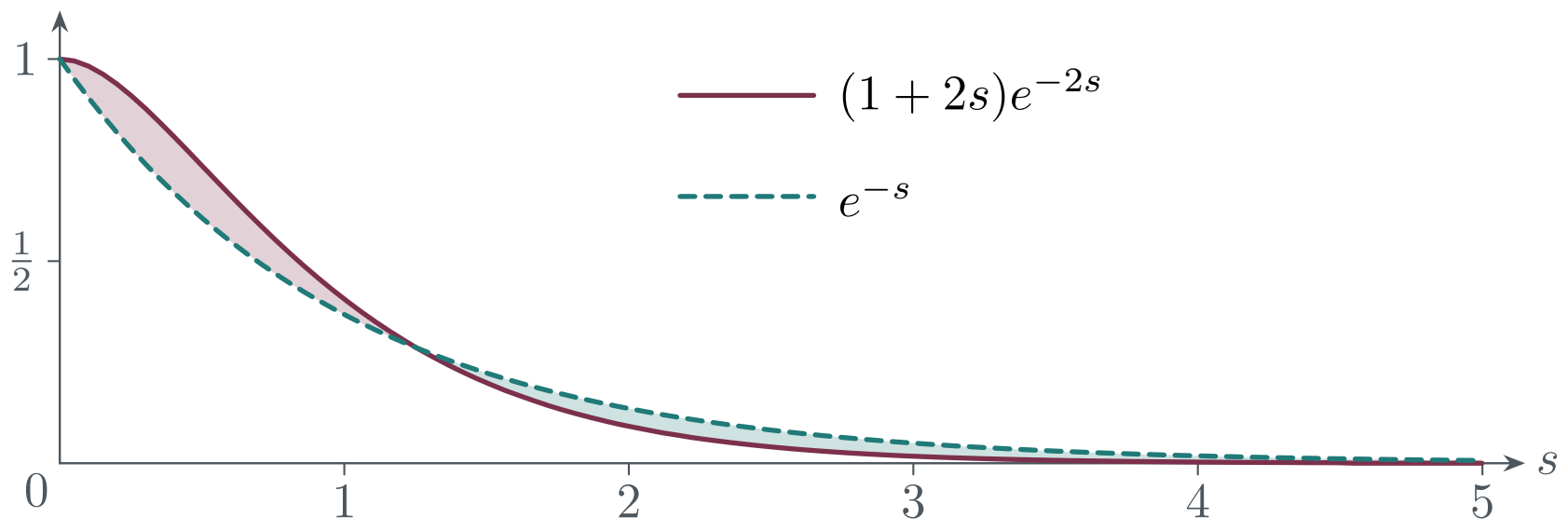
\begin{figure}[htbp]
\centering
\begin{tikzpicture}[bkrplot,x=2.02cm,y=2.87cm]
  % The positive root of 1+2s=exp(s) is 1.256431209...
  \def\crossing{1.25643121}
  \fill[ember!22] plot[domain=0:\crossing,samples=55] (\x,{(1+2*\x)*exp(-2*\x)})
       -- plot[domain=\crossing:0,samples=55] (\x,{exp(-\x)}) -- cycle;
  \fill[ocean!22] plot[domain=\crossing:5,samples=85] (\x,{exp(-\x)})
       -- plot[domain=5:\crossing,samples=85] (\x,{(1+2*\x)*exp(-2*\x)}) -- cycle;
  \draw[ax] (0,0) -- (5.15,0) node[ttick,right] {$s$};
  \draw[ax] (0,0) -- (0,1.12);
  \node[ttick,below left] at (0,0) {$0$};
  \foreach \x in {1,2,3,4,5}
    \draw[axisink] (\x,0) -- ++(0,-.028) node[ttick,below] {$\x$};
  \foreach \y/\val in {0.5/{\tfrac12},1/1}
    \draw[axisink] (0,\y) -- ++(-.04,0) node[ttick,left] {$\val$};
  \draw[data,ember] plot[domain=0:5,samples=100] (\x,{(1+2*\x)*exp(-2*\x)});
  \draw[data,ocean,dash pattern=on 3pt off 2.2pt] plot[domain=0:5,samples=100] (\x,{exp(-\x)});
  \draw[data,ember] (2.18,.91)--(2.65,.91) node[right,lab,xshift=3pt,text=black] {$(1+2s)e^{-2s}$};
  \draw[data,ocean,dash pattern=on 3pt off 2.2pt] (2.18,.66)--(2.65,.66)
      node[right,lab,xshift=3pt,text=black] {$e^{-s}$};
\end{tikzpicture}
\caption{Uncovered probabilities for requirements one and two when the mass is spread
evenly over many vertices. Over the whole half-line the two shaded areas are equal.}
\label{fig:areas}
\end{figure}

%% file: 20-techniques.tex
\section{The knapsack-cover relaxation}\label{sec:prelim}

Let $n=|V|$, let $W=\sum_{e\in E}w_e$, and write $\OPT$ for the minimum
cost of an ordering. We may discard hyperedges of
weight zero and assume $W>0$. We write $(y)_+=\max\{y,0\}$ and
$\log_+ y=\max\{\log y,0\}$, with $\log_+0=0$. All logarithms are natural.

We use the standard time-indexed LP with knapsack-cover (KC)
inequalities~\cite{BGK10,SW11,BBFT21}, in assignment form. Let $x_{v,t}$
be the fraction of vertex $v$ assigned to slot $t\in\{1,\ldots,n\}$ and
$x_{v,<t}=\sum_{j<t}x_{v,j}$. The variable $u_{e,t}$ is the fraction of
hyperedge $e$ still uncovered at the start of slot $t$.
\begin{align}
  \min\quad&\sum_{e\in E}w_e\sum_{t=1}^n u_{e,t}\notag\\
  \text{s.t.}\quad
  &\sum_{v\in V} x_{v,t}=1\quad\forall t,\qquad
   \sum_{t=1}^n x_{v,t}=1\quad\forall v,\label{eq:assign}\\
  &\sum_{v\in e\setminus A}x_{v,<t}\ge (k_e-|A|)(1-u_{e,t})
      \qquad\forall e,t,\ A\subseteq e,\ |A|<k_e,\label{eq:kc}\\
  &x_{v,t}\ge0,\qquad 0\le u_{e,t}\le1.\notag
\end{align}
Write $x_{e,<t}=1-u_{e,t}$ for the fraction of $e$ covered
before slot $t$. Moving $|A|x_{e,<t}$ to the left
in~\eqref{eq:kc} and minimizing over $A\subseteq e$
gives the equivalent formulation
\begin{equation}\label{eq:kcmin}
  \sum_{v\in e}\min\{x_{v,<t},x_{e,<t}\}\ge k_e x_{e,<t}.
\end{equation}
For fixed vertex assignments, we take the largest feasible
$x_{e,<t}\in[0,1]$ at each prefix. This can only improve
the objective. As the vertex prefixes increase, these values
are nondecreasing, with $x_{e,<1}=0$ and $x_{e,<n+1}=1$.
Define $x_{e,t}=x_{e,<t+1}-x_{e,<t}$. Thus both
$(x_{v,t})_t$ and $(x_{e,t})_t$ are probability distributions
over slots. We fix such a solution and write
$\LP=\sum_e w_e\sum_{t=1}^n(1-x_{e,<t})$ for its value.

%% file: 30-rounding.tex
\section{Bidirectional kernel rounding}\label{sec:algorithm}

The rounding rule has three ingredients. The backward kernel determines
how quickly a vertex accumulates mass, the forward kernel measures the
cost of advancing its future assignments, and a threshold compares the
two. We first describe the rule, then choose a time coordinate in which
both kernels have simple forms. We derive the threshold in
\Cref{sec:guarantee}.

\subsection{The rounding rule}\label{sec:rule}

For now, let $x_v(s')$ denote the mass assigned to $v$ at time $s'$ on a
given time axis. We apply two nonnegative linear kernels to this assignment,
one looking back and one looking ahead,
\[
  A_v(s)=\sum_{s'\le s}K^-(s,s')\,x_v(s'),\qquad
  B_v(s)=\sum_{s'>s}K^+(s,s')\,x_v(s'),
\]
with integrals in place of sums for a continuous distribution of mass. BKR combines the two kernel values pointwise via a function $\Phi$.
For each vertex $v$, this gives a distribution function
$X_v(s)=\Pr(\tau_v\le s)=\Phi(A_v(s),B_v(s))$.
We draw the tentative times $\tau_v$ independently from these
distributions, allowing mass at $\infty$, and order the vertices
by their tentative times.

For GMSSC we use a threshold rule. The functions $A_v$ and $B_v$
are continuous, with $A_v$ nondecreasing and $B_v$
nonincreasing, and $0\le B_v\le1$.
For a continuous nondecreasing $g:[0,1]\to[0,1]$, let
$\Phi(a,b)=a$ if $a<g(b)$ and $\Phi(a,b)=1$ otherwise.
Equivalently, draw $\alpha_v$ independently and uniformly from $(0,1)$
for each $v$ and set
\begin{equation}\label{eq:rule}
  \tau_v=\inf\bigl\{s: A_v(s)\ge\min\{\alpha_v,g(B_v(s))\}\bigr\}.
\end{equation}
This amounts to running ordinary $\alpha$-point rounding on $A_v$
up to the deterministic \emph{deadline}
$d_v=\inf\{s:A_v(s)\ge g(B_v(s))\}$, with $\inf\emptyset=\infty$.
Thus $X_v(s)=A_v(s)$ for $s<d_v$ and $X_v(s)=1$ for $s\ge d_v$.
With $g\equiv1$ we recover ordinary $\alpha$-point rounding on the
backward kernel. For GMSSC we will take $g(0)=0$, so a vertex whose
assignment is complete is scheduled immediately if it is still missing. It may,
however, be scheduled with certainty much earlier, depending
on when its remaining mass arrives. \Cref{fig:rule} illustrates this for two vertices with identical
past assignments but different deadlines.

\input{fig-rule}

\paragraph{Comparison with linear kernels.}
Suppose $\Pr(\tau_v\le t)=\min\{1,(\mathcal K x_v)(t)\}$
for a common nonnegative linear operator $\mathcal K$ that
may use future assignments. If $x_{a,t'}\le m x_{v,t'}$
for every $t'$ and some $m\ge1$, then
\begin{equation}\label{eq:proportional}
  \Pr(\tau_a\le t)\le m\Pr(\tau_v\le t)\qquad\text{for all }t.
\end{equation}
The lower bound in \fullref{app:linear}{Appendix~A} uses only this consequence of linearity.
To see how BKR can violate~\eqref{eq:proportional}, recall the example in
\Cref{sec:approach} with $m>1$. At time $s$, all the mass of $a$ and a
fraction $1/m$ of each small vertex $v$ arrive together. The rest of $v$'s
mass arrives later. At that instant the backward kernel gives
$A_a(s)=A_v(s)=0$, while the forward kernel gives $B_a(s)=0<B_v(s)$.
Our threshold satisfies $g(0)=0<g(B_v(s))$, so $a$ is scheduled with
certainty and $v$ with probability zero.

\subsection{The cost of scheduling a vertex}\label{sec:vertexcost}

A vertex scheduled at an early position can delay the coverage of
hyperedges to which it does not even belong. To account for this cost,
sum over positions. Each hyperedge pays its weight once per position up
to and including the one that covers it. Thus
\[
  \cost(\sigma)=\sum_{v\in V}\ \sum_{e:\,\Cov_\sigma(e)\ge\sigma(v)} w_e,
\]
where $\sigma(v)$ is the position of $v$. The inner sum is the
weight still uncovered immediately before $v$ is scheduled.
Let $T_e$ denote the tentative cover time of $e$, i.e., the
$k_e$-th smallest tentative time among its vertices. The expected
weight still uncovered just before time $s$ is
\begin{equation}\label{eq:U}
  U(s)=\sum_{e\in E}w_e\Pr(T_e\ge s).
\end{equation}
Since $v$ may itself help cover a hyperedge $e$, its tentative
time $\tau_v$ and $T_e$ need not be independent. The following
lemma allows us to use an independent copy of $\tau_v$ at an
additional cost of at most $W$.

\begin{lemma}\label[lemma]{lem:vertexcost}
Let $\sigma$ order the vertices by their independent tentative
times, breaking ties arbitrarily. Then
\begin{equation}\label{eq:vertexcost}
  \E[\cost(\sigma)]\le W+\sum_{v\in V}\E[U(\tau_v')],
\end{equation}
where $\tau_v'$ is an independent copy of $\tau_v$.
\end{lemma}

\begin{proof}
Let $T_{e,-v}$ be the cover time of $e$ after $v$ is moved to the front for free. Thus
$T_{e,-v}=T_e$ if $v\notin e$, and $T_{e,-v}$ is the $(k_e-1)$-st smallest tentative
time in $e\setminus\{v\}$ if $v\in e$, with value $-\infty$ if $k_e=1$. If $v$ precedes
the $k_e$-th vertex of $e$ in $\sigma$, then moving $v$ to the front does not change
which vertex covers $e$, and hence $\tau_v\le T_{e,-v}$. Counting the predecessors of the
covering vertex gives
\begin{equation}\label{eq:pred}
  \Cov_\sigma(e)\le1+\sum_{v\in V}\ind{\tau_v\le T_{e,-v}}.
\end{equation}
The time $T_{e,-v}$ depends only on the tentative times of the other vertices, and
$T_{e,-v}\le T_e$. Therefore $\Pr(\tau_v\le T_{e,-v})=\Pr(\tau_v'\le T_{e,-v})\le\Pr(\tau_v'\le T_e)$.
Multiplying by $w_e$ and summing over $e$ and $v$ proves the claim.
\end{proof}
\subsection{Measuring time by the remaining weight}\label{sec:labels-def}

In~\eqref{eq:vertexcost} we evaluate the expected uncovered
weight at an independent copy of the tentative time of $v$.
What is the corresponding charge for $v$ in the LP?
To answer this question we spread the assignments in each
slot uniformly over a unit interval.

For a vertex or hyperedge $i$, let $\bar x_i(u)$ be the
fraction assigned by time $u$. Thus $\bar x_i(j)=x_{i,<j+1}$
at integer times and $\bar x_i$ is linear between them.
The \emph{remaining weight} at time $u$ is
$R(u)=\sum_{e\in E}w_e(1-\bar x_e(u))$. It decreases
continuously from $R(0)=W$ to $R(n)=0$.
A fraction of $i$ assigned at time $u$ receives the
\emph{label} $R(u)$. We describe the labels of $i$ by a
random variable $\rho_i\in[0,W]$, namely $\rho_i=R(u)$ for
$u$ drawn from the distribution function $\bar x_i$.
In particular, the LP charge we assign to vertex $v$ is
$\E[\rho_v]=\int_0^n R(u)\,d\bar x_v(u)$.

\begin{lemma}\label[lemma]{lem:labels}
The labels satisfy the following.
\begin{enumerate}[label=(\alph*),itemsep=1pt,topsep=3pt]
\item\label{it:lp} $\sum_{v}\E[\rho_v]=\LP-\frac W2$.
\item\label{it:cap} $\sum_ew_e\Pr(\rho_e\le q)\le q$ for every $q>0$.
\item\label{it:kc} For every $q>0$ and every hyperedge $e$,
\(\displaystyle
\sum_{v\in e}\min\{\Pr(\rho_v\ge q),\Pr(\rho_e\ge q)\}\ge k_e\Pr(\rho_e\ge q).
\)
\end{enumerate}
\end{lemma}

\begin{proof}
By~\eqref{eq:assign}, $\sum_v\bar x_v'(u)=1$ in the interior of every slot. Hence
\[
  \sum_v\E[\rho_v]=\int_0^nR(u)\,du=\sum_{j=1}^n\frac{R(j-1)+R(j)}2=\LP-\frac W2,
\]
because $\LP=\sum_{j=1}^nR(j-1)$ and $R(0)-R(n)=W$. For~\ref{it:cap}, the weighted
hyperedge mass assigned during $[u,u+du]$ equals the decrease $-dR(u)$. The mass with
labels at most $q$ is therefore $\min\{q,W\}$. For~\ref{it:kc}, note that
\eqref{eq:kc} is linear in the prefixes, so it holds for the interpolated prefixes at
every $u\in[0,n]$, and so does~\eqref{eq:kcmin}. Since $R$ is nonincreasing and
continuous, $\{u:R(u)\ge q\}$ is an interval $[0,u_q]$ for $q\le W$, and
$\Pr(\rho_i\ge q)=\bar x_i(u_q)$ for every $i$. For $q>W$ both sides are zero.
\end{proof}

By \Cref{lem:vertexcost} and part~\ref{it:lp}, a factor of four follows once we show
that
\begin{equation}\label{eq:target}
  \E[U(\tau_v')]
= \sum_{e\in E} w_e \Pr(\tau_v' \le T_e)
\le 4\E[\rho_v]
\qquad \text{for every vertex }v.
\end{equation}
The benefit of this choice of time coordinate is part~\ref{it:cap}.
However irregular the LP solution, the weighted mass of the hyperedges
is uniform on $[0,W]$. The upper bound in~\ref{it:cap} will suffice.
Part~\ref{it:kc} retains the KC inequalities for each individual
hyperedge. The analysis uses the LP only through these three properties.

\subsection{The backward-looking kernel}\label{sec:backward}

Since the remaining weight $q$ decreases over time, we use $t=1/q$
as an increasing time coordinate. Under the harmonic kernel $\beta/t$,
a unit assigned at $t'$ accumulates mass
$\int_{t'}^t\beta\,du/u=\beta\log(t/t')$ by time $t\ge t'$.
It is therefore convenient to work in logarithmic time. For $\beta>1$ let
\[
  s=\beta\log t=-\beta\log q,\qquad \theta_i=-\beta\log\rho_i,\qquad
  F_i(s)=\Pr(\theta_i\le s)=\Pr(\rho_i\ge e^{-s/\beta}),
\]
where $\theta_i=\infty$ if $\rho_i=0$. In this coordinate, the transformed mass
accumulated by time $s$ is
\begin{equation}\label{eq:A}
  A_v(s)=\int_{-\infty}^sF_v(y)\,dy=\E[(s-\theta_v)_+] .
\end{equation}
Thus $K^-(s,\theta)=(s-\theta)_+$, and every fraction contributes at unit rate per unit
of mass from its own time onward. In particular, before the deadline, $v$ is scheduled
with density $A_v'=F_v$.

\paragraph{The choice of $\beta$.}
To see which value of $\beta$ to use, consider the following benchmark
for requirement one. Spread a unit of mass evenly over $m$ vertices at a
common label $q$, with their remaining assignments arbitrarily late.
For fixed $y$ and large $m$, the probability of missing all of them after
$y$ units of logarithmic time is $(1-y/m)^m$, which tends to $e^{-y}$.
Thus in the limit a hyperedge with label $q$ is covered at time
$-\beta\log q+Z$, where $Z\sim\Exp(1)$.

A unit of vertex mass with label $r$ starts generating scheduling
density one at time $-\beta\log r$. If we allow it to continue indefinitely,
it pays for the whole interval from this time until the hyperedge is
covered, if any. Integrating over the uniform mass of labels and
extending the upper limit from $W$ to $\infty$ gives the benchmark charge
\begin{equation}\label{eq:ideal}
\begin{aligned}
  \int_0^\infty\E\biggl[\Bigl(Z+\beta\log\frac rq\Bigr)_{\!+}\biggr]dq
  &=\int_0^r\Bigl(1+\beta\log\frac rq\Bigr)dq+\int_r^\infty\Bigl(\frac rq\Bigr)^{\!\beta}dq
  =\frac{\beta^2}{\beta-1}\,r .
\end{aligned}
\end{equation}
Here we split at $q=r$ and use the exponential tail for $q>r$.
The LP pays $r$ for the same unit. Since
$\beta^2/(\beta-1)=4+(\beta-2)^2/(\beta-1)$, the ratio is minimized at
$\beta=2$, where it equals four. We therefore fix
$\beta=2$, so $s=-2\log q$ and $q=e^{-s/2}$.
General instances differ from this calculation in two ways. Hyperedges may
have larger requirements and labels spread over a wide range, and a vertex stops
generating density at its deadline, when its remaining probability is scheduled at once.

\subsection{The forward-looking kernel}\label{sec:forward}

At time $s$ the remaining weight is $q=e^{-s/2}$. Suppose that we bring all future
assignments of $v$ forward to the present. A fraction with label $r<q$ then receives the
label $q$, and by \Cref{lem:labels}\ref{it:lp} this increases the LP cost attributed to
$v$ by $q-r$ per unit of mass. Fractions that are already present are unaffected. The
total increase is $\E[(q-\rho_v)_+]$. Relative to the current remaining weight it equals
\begin{equation}\label{eq:B}
  B_v(s)=\frac{\E[(q-\rho_v)_+]}{q}=\E\Bigl[1-e^{-(\theta_v-s)_+/2}\Bigr],
\end{equation}
that is, $K^+(s,\theta)=1-e^{-(\theta-s)_+/2}$. This is our forward-looking kernel. A
fraction that is due soon contributes little to $B_v$, and a fraction in the distant
future contributes almost its full mass. Moreover, $B_v$ is continuous and
nonincreasing, and $B_v(s)=0$ exactly when $v$ is fully assigned by time $s$. We will
also use the equivalent expressions
\begin{equation}\label{eq:M}
  1-B_v(s)=\E\biggl[\min\Bigl\{1,\frac{\rho_v}q\Bigr\}\biggr]
  =\frac12\int_0^\infty e^{-y/2}F_v(s+y)\,dy ,
\end{equation}
where the second one follows from $e^{-(\theta-s)_+/2}=\frac12\int_{(\theta-s)_+}^\infty
e^{-y/2}\,dy$.
The first expression is the fraction of the current cost already
accounted for by the LP, capped at one for each assignment.
We will see the second expression again in~\eqref{eq:future}, where it
bounds how much the future assignments of $v$ can still help cover a
hyperedge.

\subsection{The algorithm}\label{sec:alg}

\Cref{alg:bkr} is the rule~\eqref{eq:rule} with the kernels~\eqref{eq:A}
and~\eqref{eq:B} and the threshold
\begin{equation}\label{eq:g}
  g(b)=\min\Bigl\{\frac32b,\frac{1+b}2\Bigr\}.
\end{equation}
We derive this threshold in \Cref{sec:threshold}.
To see the effect of the threshold, return to \Cref{fig:rule}.
At time $s=1$, we have $A_u(1)=A_v(1)=1/2$, but $ g(B_u(1))=\tfrac34(1-e^{-1/2})<\tfrac12
  <\tfrac34(1-e^{-7/2})=g(B_v(1)).$
Thus $u$ is certain by time $1$, while $v$ has been scheduled with probability $1/2$.

\begin{algorithm}[H]
\caption{Bidirectional kernel rounding for GMSSC}
\label{alg:bkr}
\begin{algorithmic}[1]
\Require A feasible solution of the knapsack-cover relaxation.
\setlength{\itemsep}{2pt}

\State Compute the distribution of each $\rho_v$.
  \Comment{Label each fraction by the remaining LP weight}

\State Independently for each vertex $v$, draw $\alpha_v$
uniformly from $(0,1)$ and set
\begin{equation}\label{eq:alg}
  \tau_v=\inf\Bigl\{s:A_v(s)\ge
  \min\Bigl\{\alpha_v,\tfrac32B_v(s),
  \tfrac{1+B_v(s)}2\Bigr\}\Bigr\},
\end{equation}
where $A_v(s)=\E[(s-\theta_v)_+]$,
$B_v(s)=\E[1-e^{-(\theta_v-s)_+/2}]$
and $\theta_v=-2\log\rho_v$.

\State \Return the vertices in nondecreasing order of $\tau_v$,
breaking ties arbitrarily.
\end{algorithmic}
\end{algorithm}
The deadline $d_v$ is finite whenever $\Pr(\rho_v>0)>0$, since then $A_v(s)\to\infty$.
If $\rho_v=0$ almost surely, the LP assigns $v$ only after covering all hyperedges.
By \Cref{lem:labels}\ref{it:kc} for $q\to0$, every hyperedge $e$ contains at least $k_e$
vertices with finite deadlines, so $T_e<\infty$ and \Cref{lem:vertexcost} applies.
\Cref{app:deterministic} gives a deterministic, strongly
polynomial-time implementatiom of this rounding scheme.

%% file: fig-rule.tex
% Drop-in TikZ figure. Requires tikz, arrows.meta, and cleveref as in the paper.
% The coordinates are for Algorithm 1 on the interval 0 <= s <= 2.
\begin{figure}[htbp]
\centering
\begingroup
\definecolor{bkrInk}{HTML}{3F4B52}
\definecolor{bkrU}{HTML}{007B77}
\definecolor{bkrV}{HTML}{9F244A}
\definecolor{bkrGuide}{HTML}{8796A1}
\begin{tikzpicture}[
  x=2.95cm,y=3.56cm,font=\small,line cap=round,line join=round,
  bkr axis/.style={draw=bkrInk,line width=.46pt,-{Stealth[length=4.4pt,width=3.4pt]}},
  bkr guide/.style={draw=bkrGuide!75,densely dotted,line width=.48pt},
  bkr read/.style={draw=bkrInk!52,dash pattern=on 2.6pt off 2.3pt,line width=.55pt},
  bkr curve/.style={line width=1.05pt},
  bkr tick/.style={inner sep=1.6pt,text=bkrInk},
  bkr label/.style={inner sep=1pt}
]
  % A(s)=s/2. Each deadline solves d/2=3/4(1-exp((d-T)/2)).
  \def\du{0.71215697}\def\dv{1.44345989}
  \def\au{0.35607848}\def\av{0.72172994}
  \def\sepX{7.87cm}
  \foreach \offset in {0cm,\sepX}{
    \begin{scope}[xshift=\offset]
      \draw[bkr guide] (0,1)--(2,1);
      \draw[bkr guide] (0,.5)--(1,.5);
      \draw[bkr guide] (\du,0)--(\du,\au);
      \draw[bkr guide] (\dv,0)--(\dv,\av);
      \draw[bkr read] (1,0)--(1,1);
      \draw[bkr axis] (0,0)--(2.12,0) node[right,bkr tick] {$s$};
      \draw[bkr axis] (0,0)--(0,1.10);
      \node[bkr tick,below left] at (0,0) {$0$};
      \node[bkr tick,left] at (0,1) {$1$};
      \node[bkr tick,left] at (0,.5) {$\tfrac12$};
      \foreach \x in {1,2}{
        \draw[bkrInk,line width=.5pt] (\x,0)--++(0,-.024);
        \node[bkr tick,below] at (\x,-.02) {$\x$};
      }
      \node[below,bkrU] at (\du,0) {$d_u$};
      \node[below,bkrV] at (\dv,0) {$d_v$};
    \end{scope}
  }
  % Left panel: kernel mass and the two thresholds.
  \draw[bkr curve,bkrInk] (0,0)--(2,1);
  \draw[bkr curve,bkrU,dash pattern=on 3pt off 2pt]
     plot[domain=0:2,samples=65] (\x,{.75*(1-exp((\x-2)/2))});
  \draw[bkr curve,bkrV,dash pattern=on 5pt off 1.9pt on 1pt off 1.9pt]
     plot[domain=0:2,samples=65] (\x,{.75*(1-exp((\x-8)/2))});
  \node[bkr label,bkrInk,fill=white] at (1.075,.891) {$A_u=A_v$};
  \draw[bkrInk,line width=.46pt] (1.40,.89)--(1.70,.85);
  \node[bkr label,bkrV] at (.32,.846) {$g(B_v)$};
  \node[bkr label,bkrU] at (.32,.598) {$g(B_u)$};
  \fill[bkrU] (\du,\au) circle(2.05pt);
  \fill[bkrV] (\dv,\av) circle(2.05pt);
  \draw[white,fill=bkrInk,line width=.6pt] (1,.5) circle(2.25pt);
  \node[below,bkrInk] at (1,-.163) {(a) Accumulated mass and thresholds};
  % Right panel: each CDF follows A until its deadline, then jumps to 1.
  \begin{scope}[xshift=\sepX]
    \draw[bkr curve,bkrInk] (0,0)--(\du,\au);
    \draw[bkr curve,bkrU] (\du,1)--(\dv,1);
    \draw[bkr curve,bkrV] (\du,\au)--(\dv,\av);
    \draw[bkr curve,bkrInk] (\dv,1)--(2,1);
    \foreach \x/\y/\col in {\du/\au/bkrU,\dv/\av/bkrV}{
      \draw[\col,densely dashed,line width=.74pt] (\x,\y)--(\x,1);
      \draw[draw=\col,fill=white,line width=.84pt] (\x,\y) circle(2pt);
      \fill[\col] (\x,1) circle(2.05pt);
    }
    \draw[white,fill=bkrU,line width=.6pt] (1,1) circle(2.45pt);
    \draw[white,fill=bkrV,line width=.6pt] (1,.5) circle(2.45pt);
    \node[bkrU,bkr label,left] at (.65,.815) {$\Pr(\tau_u\le s)$};
    \node[bkrV,bkr label,right,fill=white] at (1.38,.365) {$\Pr(\tau_v\le s)$};
    \draw[bkrV,line width=.46pt] (1.43,.44)--(1.21,.605);
    \node[below,bkrInk] at (1,-.163) {(b) Scheduling probabilities};
  \end{scope}
\end{tikzpicture}
\endgroup
\caption{Two vertices with identical past assignments under
\Cref{alg:bkr}. Both receive half their mass at time zero.
The remaining half arrives at time $2$ for $u$ and at time $8$
for $v$. Although they accumulate mass at the same rate, the
earlier arrival of $u$'s remaining mass gives it a lower threshold
and hence an earlier deadline (left). By time $1$, $u$ is certain,
while $v$ has been scheduled with probability only $1/2$ (right).}
\label{fig:rule}
\end{figure}
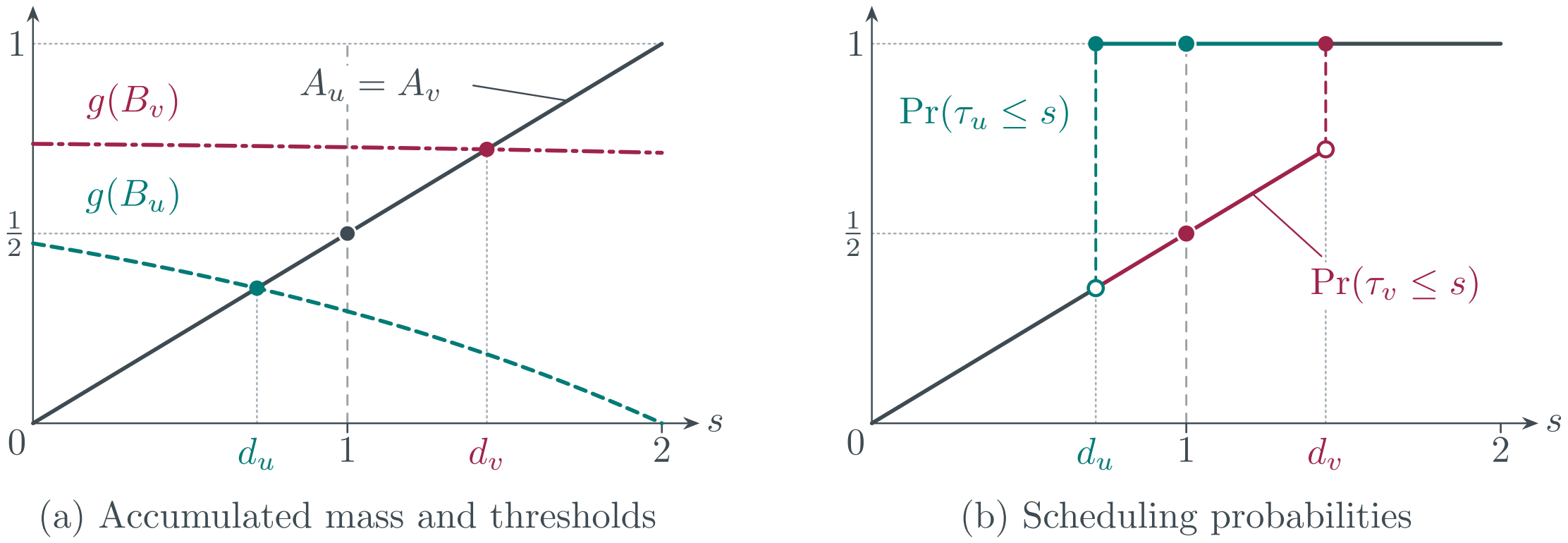

%% file: 40-guarantee.tex
\section{The approximation guarantee}\label{sec:guarantee}

We derive the threshold~\eqref{eq:g} and prove the following guarantee,
assuming a bound on cover times (\Cref{lem:cover}) that we prove in
\Cref{sec:single}.

\begin{theorem}\label{thm:random}
The random ordering $\sigma$ produced by \Cref{alg:bkr} satisfies
\[
  \E[\cost(\sigma)]\le W+4\sum_{v\in V}\E[\rho_v]=4\,\LP-W .
\]
\end{theorem}

By \Cref{lem:vertexcost,lem:labels} it suffices to prove~\eqref{eq:target}.
The threshold affects $\E[U(\tau_v')]$ in two opposite ways. For a fixed
curve $U$, raising $g$ delays $\tau_v'$ and can only decrease the charge
to $v$. But it also delays the vertices that cover each hyperedge and can
increase $U$. We first ask how much a single vertex can cost for a given
$U$. This tells us which bounds on the cover times we need.

\subsection{Global cost}\label{sec:column}

Fix a nonincreasing curve $U\ge 0$. Consider a single vertex
with positive LP cost $\E[\rho]$, and suppress the vertex
subscript. Our goal is to bound the ratio
$\E[U(\tau)]/\E[\rho]$ over all possible distributions of its
LP assignments.

Let $H$ be the deadline of the vertex. We know
$A(H)=g(B(H))$. Write $a=A(H)$ and $b=B(H)$. Before $H$ the vertex is scheduled with density $F$, and at $H$ with the remaining
probability $1-a$. Hence
\begin{equation}\label{eq:EU}
  \E[U(\tau)]
  =\int_{-\infty}^H F(s)U(s)\,ds+(1-a)U(H).
\end{equation}

How large can $\E[U(\tau)]/\E[\rho]$ be? Consider a vertex that receives a fraction $p$ at
time $H-t$ and the rest at time $\infty$. Then $a=pt$
and $b=1-p$. Let $q_H=e^{-H/2}$ be the remaining LP
weight at time $H$. The first fraction has label
$q_H e^{t/2}$ and the rest has label zero. Thus
\[
  \frac{\E[U(\tau)]}{\E[\rho]}
  =
  \frac{
    p\int_{H-t}^{H}U(s)\,ds+(1-pt)U(H)
  }{p q_H e^{t/2}}.
\]

This expression suggests measuring both the area under $U$
and its value at the deadline in units of $q_H$. Define
\[
  \mathcal I_H(t)
  = \frac{1}{q_H}\int_{H-t}^{H}U(s)\,ds
  \quad (t\ge 0),
  \qquad
  \mathcal C_H = \frac{U(H)}{q_H}.
\]
The ratio becomes
\[
  \frac{\E[U(\tau)]}{\E[\rho]}
  = e^{-t/2}
    \left[
      \mathcal I_H(t)
      +\frac{1-a}{1-b}\mathcal C_H
    \right].
\]

For a fixed interval length $t$, the threshold $g$ enters
this expression only through the coefficient of
$\mathcal C_H$. Since $a=g(b)=t(1-b)$, we can express
this coefficient as a function of $t$. For continuous,
nondecreasing, concave $g$ with $g(0)=0$ and $g(1)=1$,
let $b_t\in[0,1)$ be the unique solution of
$g(b_t)=t(1-b_t)$. We write
\begin{equation}\label{eq:phi}
  \varphi_g(t)=\frac{1-g(b_t)}{1-b_t}=\frac1{1-b_t}-t .
\end{equation}
For any $t\ge0$, setting $p=1-b_t$ gives deadline $H$.
The next lemma shows that these two-point distributions suffice.
Bansal et al.~\cite{BBFT21} used a similar reduction for a hyperedge. Here we
apply it to a vertex and must also account for the probability of
scheduling it at its deadline.

\begin{lemma}[Extremal vertex]\label[lemma]{lem:column}
Let $g\colon[0,1]\to[0,1]$ be continuous, nondecreasing
and concave with $g(0)=0$ and $g(1)=1$.
For any bounded nonnegative label $\rho$ with $\E[\rho]>0$
and corresponding deadline $H$, we have
\[
  \frac{\E[U(\tau)]}{\E[\rho]}
  \le\sup_{t\ge0}\,
  e^{-t/2}\bigl[\calI_H(t)+\varphi_g(t)\,\calC_H\bigr].
\]
\end{lemma}

\begin{proof}
We bound the ratio by a weighted average of the two-point
ratios. The integral in~\eqref{eq:EU} already splits over
the LP fractions. To handle the mass scheduled at the
deadline, we use the convexity of $\varphi_g$, which we
establish first.

For $t>0$ and $\varphi=\varphi_g(t)$ we
have $g(b_t)=t/(t+\varphi)$ and $b_t=1-1/(t+\varphi)$. A line $a=cb+d$ supporting the graph of $g$ from above satisfies
$c+d\ge g(1)=1$, and substituting these expressions into $g(b_t)\le cb_t+d$ gives $\varphi\ge\frac{c}{c+d}-(1-\frac1{c+d})t ,$
with equality if the line touches the graph at $b_t$. So $\varphi_g$ is a supremum of affine
functions on $(0,\infty)$, and it is continuous at $t=0$.

Now let $T=(H-\theta)_+$ and $Y=e^{-(\theta-H)_+/2}$,
with $Y=0$ if $\theta=\infty$. Then $\rho=q_H Y e^{T/2}$.
Since $Y=1$ whenever $T>0$, we have $YT=T$.
By~\eqref{eq:M} and~\eqref{eq:A} at $s=H$,
$\E[Y]=1-b>0$ and $\E[YT]=\E[T]=a$. Exchanging the
order of integration in~\eqref{eq:EU} and using $\calI_H(0)=0$, we get
\[
  \frac{\E[U(\tau)]}{q_H}=\E[\calI_H(T)]+(1-a)\,\calC_H
  =\E[Y\calI_H(T)]+(1-a)\,\calC_H .
\]
Under the probability measure with density $Y/(1-b)$, the mean of $T$ is $a/(1-b)$. By
the definition of $\varphi_g$ and Jensen's inequality, we have $ 1-a=(1-b)\,\varphi_g(\frac a{1-b})\le\E[Y\varphi_g(T)].$
Consequently
\[
  \frac{\E[U(\tau)]}{\E[\rho]}\le
  \frac{\E\bigl[Y\bigl(\calI_H(T)+\varphi_g(T)\,\calC_H\bigr)\bigr]}{\E[Ye^{T/2}]},
\]
which is a weighted average of the values
$e^{-t/2}[\calI_H(t)+\varphi_g(t)\calC_H]$ with weights proportional to $Ye^{T/2}$.
\end{proof}

The discount $Y$ is the same one used in the forward kernel. It measures how
much a fraction contributes to the LP cost relative to the deadline. The key
identity $YT=T$ holds because every fraction with a nontrivial discount arrives
after the interval has ended.

\subsection{Local coverage}\label{sec:coverbounds}

By \Cref{lem:column}, the target~\eqref{eq:target} follows from
\begin{equation}\label{eq:need}
  \calI_H(t)+\varphi_g(t)\,\calC_H\le4e^{t/2}\qquad\text{for all }H\in\R,\ t\ge0 .
\end{equation}
We now need upper bounds on $\calI_H(t)$ and $\calC_H$.
The next lemma gives both under a single condition on
how late we may set each vertex's deadline.
\begin{lemma}[Cover times]\label[lemma]{lem:cover}
Let $\tau_v$ be the earlier of a fixed deadline $d_v$ and
the $\alpha_v$-point of $A_v$, where the $\alpha_v$ are
independent and uniform on $(0,1)$. Suppose that every
vertex $v$ with $\E[\rho_v]>0$ has a finite deadline satisfying
\begin{equation}\label{eq:covcond}
  A_v(d_v)\le\gcov(B_v(d_v)),
  \qquad
  \gcov(b):=\min\Bigl\{\frac{6b}{3+2b},\frac{3b}{1+2b}\Bigr\},
\end{equation}
and that $d_v=\infty$ for all other vertices.
Then the resulting uncovered-weight curve $U$ defined
by~\eqref{eq:U} satisfies, for every $H\in\R$,
\begin{equation}\label{eq:cover}
  \calC_H\le\frac{11}3,\qquad
  \calI_H(\log4)\le4\log4,\qquad
  \calI_H(t)\le4e^{t/2}-2\quad(t\ge0).
\end{equation}
\end{lemma}
Under our rounding rule, $A_v(d_v)=g(B_v(d_v))$ at every
finite deadline, so~\eqref{eq:covcond} holds whenever
$g\le\gcov$.
To see where~\eqref{eq:covcond} comes from, consider a vertex $v$ at its
deadline $d_v$ and write $a=A_v(d_v)$ and $b=B_v(d_v)$.
With probability $1-a$ it is still missing, and making it
certain helps cover the hyperedges containing it. In exchange,
these hyperedges lose the contribution that the future
assignments of $v$ could have made.
The forward kernel bounds this contribution through $1-b$.
In \Cref{sec:single} we show that the gain covers the loss
provided $a-b\le b\min\{(1-a)+\frac a3,\,2(1-a)\}$, which
is equivalent to~\eqref{eq:covcond}. The two terms in the
minimum correspond to a hyperedge missing exactly one
vertex and one missing at least two.

The last bound in~\eqref{eq:cover} is the calculation~\eqref{eq:ideal} for $\beta=2$ and
$r=q_He^{t/2}$, with a saving of $2$ because the density stops at $H$. To obtain~\eqref{eq:need}, this
saving must cover the deadline cost
$\varphi_g(t)\calC_H$. For short intervals, however,
$\varphi_g(t)$ is close to one, and the bound
$\calC_H\le11/3$ alone does not suffice. This is where
the estimate at $\log4$ comes in. As $U$ is nonincreasing, $\calI_H$ is convex
with $\calI_H(0)=0$. Taking the chord from $0$ to $\log4$ gives
\[
  \calI_H(t)\le\Ibar(t):=
  \begin{cases}4t,&0\le t\le\log4,\\4e^{t/2}-2,&t>\log4.\end{cases}
\]

\subsection{Choosing the threshold}\label{sec:threshold}

We can now combine the two bounds. Local coverage limits
how late we may set the deadlines, while global cost limits
how early we can afford to set them.
\begin{theorem}[Bidirectional kernel rounding for GMSSC]\label{thm:bkr}
Consider the rounding rule~\eqref{eq:rule} with the kernels
in~\eqref{eq:A} and~\eqref{eq:B}. Let $g\colon[0,1]\to[0,1]$ be
continuous, nondecreasing and concave, with $g(0)=0$ and $g(1)=1$.
Suppose that
\begin{align}
  \text{(local coverage)}&\qquad g(b)\le\gcov(b)
    &&\text{for }0\le b\le1,\label{eq:C}\\
  \text{(global cost)}&\qquad \Ibar(t)+\tfrac{11}3\,\varphi_g(t)\le4e^{t/2}
    &&\text{for }t\ge0.\label{eq:G}
\end{align}
Then the resulting ordering $\sigma$ satisfies
$\E[\cost(\sigma)]\le 4\,\LP-W$.
\end{theorem}

\begin{proof}
At each finite deadline, $A_v(d_v)=g(B_v(d_v))\le\gcov(B_v(d_v))$
by~\eqref{eq:C}. Thus \Cref{lem:cover} gives
$\calI_H(t)\le\Ibar(t)$ and $\calC_H\le11/3$ for every $H$.
For a vertex with $H=d_v<\infty$, \Cref{lem:column} and~\eqref{eq:G}
now give
\[
  \frac{\E[U(\tau_v')]}{\E[\rho_v]}\le\sup_{t\ge0}e^{-t/2}
  \Bigl[\Ibar(t)+\frac{11}3\varphi_g(t)\Bigr]\le4.
\]
If $\rho_v=0$ almost surely, then $\E[U(\tau_v')]=U(\infty)=0$.
Summing over all vertices and applying \Cref{lem:vertexcost}
and \Cref{lem:labels}\ref{it:lp}, we obtain
\[
  \E[\cost(\sigma)]\le W+4\sum_v\E[\rho_v]
  = W+4\Bigl(\LP-\frac W2\Bigr)=4\,\LP-W .\qedhere
\]
\end{proof}

\paragraph{Choosing $g$.}
The two conditions pull in opposite directions. Local coverage puts an
upper bound on $g$. Raising $g$ can only decrease $b_t$ and hence $\varphi_g(t)$
in~\eqref{eq:phi}, making the global cost condition easier to satisfy. The simplest choice $g(b)=b$ has $\varphi_g\equiv1$ and
violates~\eqref{eq:G}, which for $t>\log4$ requires $\varphi_g(t)\le\frac6{11}$.
The two branches of $\gcov$ meet at $b=\frac12$ with
value $\frac34$. To obtain a simple expression for
$\varphi_g$, we consider piecewise linear thresholds
with a single breakpoint at $b=\frac12$, i.e., $g_c(b)=b+c\min\{b,1-b\}$ with $0\le c\le1$.
Since $\gcov$ is concave with $\gcov(0)=0$ and $\gcov(1)=1$, condition~\eqref{eq:C} only has
to be checked at the breakpoint, where it reads $\frac{1+c}2\le\frac34$, that is,
$c\le\frac12$. On the two pieces of $g_c$ we have $a=(1+c)b$ and $1-a=(1-c)(1-b)$, which gives
\begin{equation}\label{eq:phic}
  \varphi_{g_c}(t)=\max\Bigl\{1-\frac c{1+c}\,t,\ 1-c\Bigr\}.
\end{equation}
For large $t$, condition~\eqref{eq:G} requires $1-c\le\frac6{11}$, that is, $c\ge\frac5{11}$.
So $c$ must lie in the narrow range $[\frac5{11},\frac12]$. Both terms in~\eqref{eq:phic} are
nonincreasing in $c$, so $c=\frac12$ minimizes the cost bound for all $t$ simultaneously. This is
the threshold~\eqref{eq:g} of the algorithm,
\[
  g(b)=\min\Bigl\{\frac32b,\frac{1+b}2\Bigr\},\qquad
  \varphi_g(t)=\max\Bigl\{1-\frac t3,\frac12\Bigr\},
\]
as illustrated in \Cref{fig:threshold}. We verify~\eqref{eq:G} with a little
room to spare.

\input{fig-threshold}
\begin{proof}[Proof of \Cref{thm:random}]
We have verified~\eqref{eq:C} for $g_{1/2}$.
By \Cref{thm:bkr}, it remains to check~\eqref{eq:G}.
We prove the slightly stronger bound
$\Ibar(t)+\frac{11}{3}\varphi(t)\le4e^{t/2}$, where
$\varphi(t)=\max\{1-t/3,6/11\}\ge\varphi_{g_{1/2}}(t)$.

For $t>\log4>15/11$, we have $\varphi(t)=6/11$ and
$\Ibar(t)=4e^{t/2}-2$, so the bound holds with equality.
For $0\le t\le\log4$, we have $\Ibar(t)=4t$.
Using $e^{t/2}\ge1+t/2+t^2/8$, we obtain
$4e^{t/2}-4t\ge Q(t):=4-2t+t^2/2$.
It suffices to compare $Q(t)$ with both terms in
$\frac{11}{3}\varphi(t)$.
For the constant term, $Q(t)=2+\frac12(t-2)^2\ge2$.
For the linear term,
$Q(t)-\frac{11}{3}(1-t/3)
=\frac12(t-7/9)^2+5/162>0$.
\end{proof}
In fact, every convex combination of $g_{1/2}$ and $\gcov$ satisfies
both conditions. Raising the threshold up to $\gcov$ preserves
local coverage and can only decrease $\varphi_g$.

\begin{remark}\label[remark]{rem:range}
Condition~\eqref{eq:C} was used only to bound $U$, and~\eqref{eq:G} only for the
independent copies $\tau_v'$. The proof therefore gives a more flexible statement. Let
$g_-(b)=\min\{\frac32b,\frac{5+6b}{11}\}$, for which
$\varphi_{g_-}$ is the function $\varphi$ in the proof above, and let $g_+=\gcov$.
Then $g_-\le g_{1/2}\le g_+$, and the bound of \Cref{thm:random} holds for any independent tentative
times whose distribution functions lie between those produced by the thresholds $g_+$ and
$g_-$. To see this, generate the three times $\tau_v^-\le\tau_v\le\tau_v^+$ from the same
uniform variable by inverse transform sampling. In~\eqref{eq:pred}, the event $\tau_v\le T_{e,-v}$ implies
$\tau_v^-\le T^+_{e,-v}$, where $T^+_{e,-v}$ is computed from the times $\tau^+$. The rest of the
argument applies with $U$ defined by the times $\tau^+$ and with independent copies of $\tau_v^-$.
\end{remark}

%% file: fig-threshold.tex
\begin{figure}[htbp]
\centering
\begin{tikzpicture}[bkrplot,x=5.5cm,y=3.35cm]
  \draw[helper] (0,1)--(1,1)--(1,0);
  \draw[helper] (0,.75)--(.5,.75)--(.5,0);
  \draw[ax] (0,0)--(1.11,0) node[ttick,right] {$b$};
  \draw[ax] (0,0)--(0,1.15) node[ttick,above] {$a$};
  \node[ttick,below left] at (0,0) {$0$};
  \node[ttick,below] at (.5,0) {$\tfrac12$};
  \node[ttick,left] at (0,.75) {$\tfrac34$};
  \node[ttick,below] at (1,0) {$1$};
  \node[ttick,left] at (0,1) {$1$};
  \draw[base] (0,0)--(1,1);
  \draw[data,cedar] plot[domain=0:.5,samples=40] (\x,{6*\x/(3+2*\x)})
     -- plot[domain=.5:1,samples=40] (\x,{3*\x/(1+2*\x)});
  \draw[data,ember] (0,0)--(.5,.75)--(1,1);
  \fill[ember] (.5,.75) circle(1.8pt);
  \draw[guidearrow] (.425,.445)--(.425,.614);
  \node[cedar,lab] at (.153,.645) {$\gcov$};
  \draw[cedar,leader] (.187,.60)--(.27,.46);
  \node[axisink,lab] at (.66,.478) {$g_0$};
  \node[ember,lab] at (.70,1.115) {$g_{1/2}$};
  \draw[ember,leader] (.719,1.056)--(.75,.875);
  \begin{scope}[xshift=7.42cm,x=1.855cm]
    \draw[helper] (0,.5)--(1.5,.5)--(1.5,0);
    \draw[ax] (0,0)--(3.32,0) node[ttick,right] {$t$};
    \draw[ax] (0,0)--(0,1.15);
    \node[ttick,below left] at (0,0) {$0$};
    \node[ttick,below] at (1.5,0) {$\tfrac32$};
    \node[ttick,left] at (0,1) {$1$};
    \node[ttick,left] at (0,.5) {$\tfrac12$};
    \draw[base] (0,1)--(3,1);
    \draw[data,ember] (0,1)--(1.5,.5)--(3,.5);
    \fill[ember] (1.5,.5) circle(1.8pt);
    \draw[guidearrow] (1.22,.963)--(1.22,.625);
    \node[lab,axisink,above] at (2.35,1.016) {$\varphi_{g_0}$};
    \node[lab,ember,above] at (2.35,.532) {$\varphi_{g_{1/2}}$};
  \end{scope}
\end{tikzpicture}
\caption{Raising the threshold from $g_0$ to $g_{1/2}$ lowers the endpoint cost.
The bend at $(1/2,3/4)$ maps to $(3/2,1/2)$ under~\eqref{eq:phi}.}
\label{fig:threshold}
\end{figure}
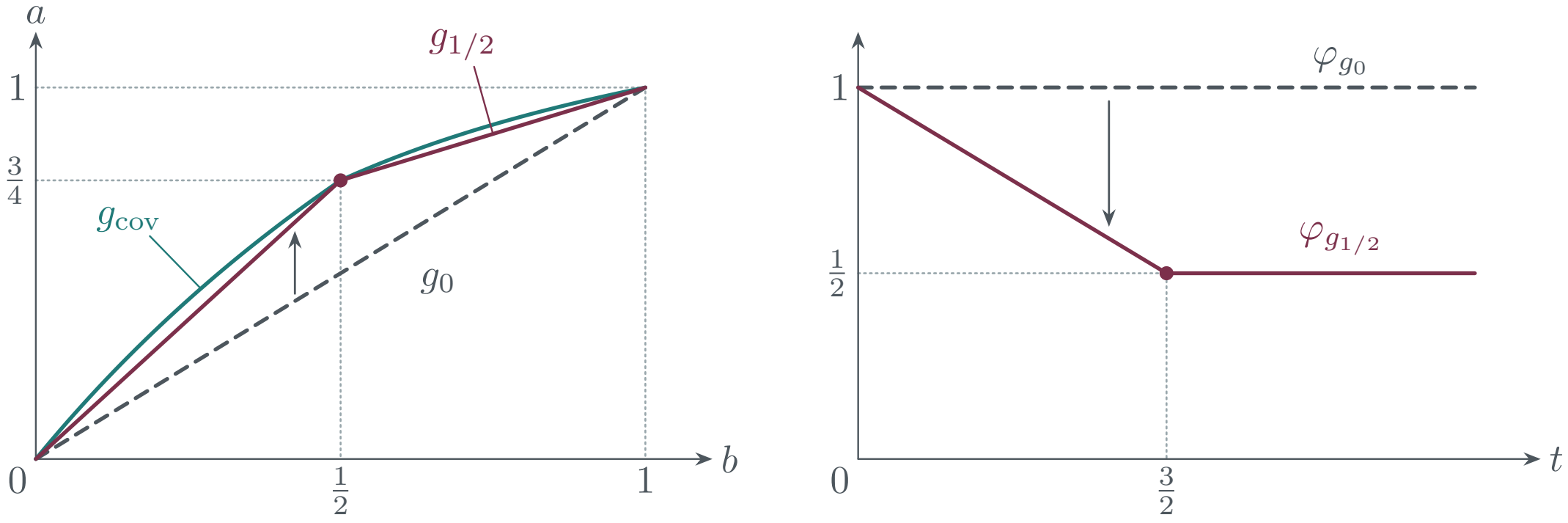

%% file: 50-Section-5.tex
\section{The cover time of a single hyperedge}\label{sec:single}

We now turn to the proof of \Cref{lem:cover}. Expanding the definition~\eqref{eq:U} of
$U$,
\begin{equation}\label{eq:expand}
  q_H\,\calC_H=\sum_ew_e\Pr(T_e\ge H),\qquad
  q_H\,\calI_H(t)=\sum_ew_e\int_{H-t}^H\Pr(T_e>s)\,ds .
\end{equation}
We bound the contribution of each hyperedge in terms of a single number,
its transformed mass at time $H$,
\begin{equation}\label{eq:Xe}
  X_e=\int_{-\infty}^HF_e(s)\,ds=\E[(H-\theta_e)_+]=\E\Bigl[2\log_+\frac{\rho_e}{q_H}\Bigr].
\end{equation}
If the LP covers $e$ long before $H$, then $X_e$ is large and we expect $T_e<H$ with high
probability. Let $Z\sim\Exp(1)$ and
\[
  \Lambda(y)=\E[(Z-y)_+]=\begin{cases}1-y,&y<0,\\e^{-y},&y\ge0,\end{cases}
\]
which is the area under the tail of an exponential variable to the right of $y$.
To interpret $\Lambda(X_e-t)$, suppose that the LP covers $e$ all at once
at time $H-X_e$ and that the rounding waits an additional exponential time
of mean one. The expected time spent waiting after $H-t$ is then exactly
$\Lambda(X_e-t)$. The next lemma shows that this quantity bounds the expected
time spent waiting during $[H-t,H]$ even when the LP covers $e$ gradually.
Let $t_0=\log4$.

\begin{lemma}[Single hyperedge]\label[lemma]{lem:single}
In the setting of \Cref{lem:cover}, every hyperedge $e$ satisfies
\begin{enumerate}[label=(\roman*),itemsep=2pt,topsep=3pt]
\item\label{it:s1} $\displaystyle\int_{H-t}^H\Pr(T_e>s)\,ds\le\Lambda(X_e-t)$ for all $t\ge0$,
\item\label{it:s2} $\Pr(T_e\ge H)\le\psi_0(X_e)$, where $\psi_0(x)=1$ for $x\le1$,
$\psi_0(x)=e^{-x}$ for $x\ge1+t_0$, and $\psi_0$ is linear in between,
\item\label{it:s3} $\displaystyle\int_{H-t_0}^H\Pr(T_e>s)\,ds\le\psi_1(X_e)$, where
$\psi_1(x)=t_0$ for $x\le1$, $\psi_1(x)=3e^{-x}$ for $x\ge1+t_0$, and $\psi_1$ is linear
in between.
\end{enumerate}
\end{lemma}

Part~\ref{it:s1} is the area comparison announced in the introduction.
Part~\ref{it:s2} controls the endpoint. For the interval of length $t_0$,
part~\ref{it:s3} improves the coefficient $e^{t_0}=4$ in~\ref{it:s1} to $3$
for large $X_e$. In \Cref{app:aggregate}, we derive \Cref{lem:cover}
by summing these bounds over all hyperedges.

We now turn to the proof of \Cref{lem:single}, arguably the
most technically involved part of this paper. Fix a hyperedge $e$ and an endpoint $H$,
and write $k=k_e$, $F=F_e$ and $z(s)=\int_{-\infty}^s F(y)\,dy$, so that
$X_e=z(H)$. Our main task is to bound the expected uncovered time
\[
  f(s)=\int_s^H\Pr(T_e>y)\,dy
\]
in terms of $z(H)-(H-s)$. This is precisely the argument $X_e-t$ in
\Cref{lem:single}\ref{it:s1} when $s=H-t$.

In the requirement-two example of~\eqref{eq:intro-area}, vertices
are scheduled according to a Poisson process of rate two in the limit.
With one vertex still missing, the expected wait is $1/2$, and with
two it is $1$. Thus, without the cutoff at $H$, the expected remaining
time until coverage is half the expected number of missing vertices.
This suggests using the expected number of missing vertices as a
potential. Two difficulties arise in the general case. The LP may
cover $e$ gradually, so the potential may decrease too slowly.
Moreover, as long as the residual requirement is positive, each
vertex that reaches its deadline reduces it by one. We correct
the potential for the first difficulty and use the forward kernel
to handle the second.

\subsection{The residual requirement}\label{sec:residual}

\paragraph{Truncating the cumulative assignments.}
A vertex of $e$ may be assigned by the LP much earlier than $e$ is covered. For the
analysis of $e$ we can ignore the excess and replace $F_i$ by $\min\{F_i,F\}$ for every
$i\in e$. We keep the notation $F_i$ for the truncated function and write
$z_i(s)=\int_{-\infty}^sF_i(y)\,dy$. By \Cref{lem:labels}\ref{it:kc},
\begin{equation}\label{eq:trunc}
  0\le F_i\le F\le1\ \text{ for }i\in e,\qquad \sum_{i\in e}F_i\ge kF .
\end{equation}
Removing one vertex now decreases the sum by at most $F$, just the amount by which the
right side drops when the requirement decreases by one.

We keep the deadlines $d_i$ and the draws $\alpha_i$, and redefine $\tau_i$ as the earlier of
$d_i$ and the first time $z_i$ reaches $\alpha_i$. This can only delay the vertices, so it
suffices to prove \Cref{lem:single} for the new times. Let
$B_i(s)=1-\frac12\int_0^\infty e^{-y/2}F_i(s+y)\,dy$, in accordance with~\eqref{eq:M}. The
truncation decreases $z_i$ and increases $B_i$. Since $\gcov$ is nondecreasing, the
hypothesis~\eqref{eq:covcond} is preserved,
\begin{equation}\label{eq:covi}
  z_i(d_i)\le\gcov(B_i(d_i))\qquad\text{if }d_i<\infty .
\end{equation}

\paragraph{Counting the missing vertices.}
At time $s$, let $\calB(s)=\{i\in e:d_i>s\}$ be the set of vertices that are not yet certain, and
let $r(s)=(k-|e\setminus\calB(s)|)_+$ be the \emph{residual requirement}. For $i\in\calB(s)$ let
$Y_i=\ind{\alpha_i\le z_i(s)}$, and let $N=\sum_{i\in\calB(s)}Y_i$.
Then $S(s):=\Pr(T_e>s)=\Pr(N<r)$.

For $r\ge1$, removing the $k-r$ vertices outside $\calB(s)$ from~\eqref{eq:trunc} leaves a
sum of at least $rF$ at every time. Integrating up to $s$ gives
\begin{equation}\label{eq:mean}
  \E[N]=\sum_{i\in\calB(s)}z_i(s)\ge r\,z(s),\qquad
  \Pr(Y_i=1)=z_i(s)\le\min\{1,z(s)\} .
\end{equation}
The $Y_i$ are independent. For a finite deadline we have $z_i(s)\le z_i(d_i)\le1$
by~\eqref{eq:covi}, and for $d_i=\infty$ we have $F_i\equiv0$.
At a deadline, $S(s)$ refers to the state after the vertex has become certain,
and $\Pr(T_e\ge s)$ to the state before. The relations~\eqref{eq:mean} hold in both states, as
well as in the intermediate states if several vertices share a deadline and are processed one by
one.

We keep $F_i$ and $z_i$ defined even after $i$ leaves $\calB$. The $z_i$ are Lipschitz continuous,
as are the probabilities obtained from the $Y_i$ between deadlines. Derivatives are understood
almost everywhere. At deadlines, $S$ can only decrease.

\subsection{Tail bounds and drift}\label{sec:drift}

We use three facts about sums of independent Bernoulli variables, proved in
\Cref{app:prob}.

\begin{lemma}\label[lemma]{lem:bernoulli}
Let $N=\sum_iY_i$ be a sum of independent Bernoulli variables with means $p_i$, and let
$\pi_j=\Pr(N=j)$.
\begin{enumerate}[label=(\alph*),itemsep=2pt,topsep=3pt]
\item\label{it:trunc} For every integer $j$,
$\displaystyle\E[N\,\ind{N\le j}]=\sum_ip_i\Pr(N-Y_i<j)\ge\E[N]\cdot\Pr(N<j)$.
\item\label{it:adj} If $j\ge1$, $p_i\le\nu\le1$ for all $i$ and $\E[N]\ge j\nu$, then
$[1+(j-1)(1-\nu)]\,\pi_j\ge\nu\,\pi_{j-1}$.
\item\label{it:pois} If $r\ge2$ is an integer and $\E[N]\ge rz$ with $z\ge1$, then
$\Pr(N<r)\le\frac12\,z\,e^{-2(z-1)}$.
\end{enumerate}
\end{lemma}

Applied to~\eqref{eq:mean}, part~\ref{it:pois} and the product bound
$\prod_{i\in\calB}(1-z_i)\le e^{-\sum_{i\in\calB}z_i}$ give
\begin{equation}\label{eq:tail}
  S\le e^{-z}\ \text{ if }r=1,\qquad
  S\le\tfrac12\,z\,e^{-2(z-1)}\ \text{ if }r\ge2\text{ and }z\ge1 .
\end{equation}

The tail bounds in~\eqref{eq:tail} depend on the mass $z(s)$ already
accumulated, whereas \Cref{lem:single}\ref{it:s1} calls for a bound
in terms of $z(H)-(H-s)$. The difference is precisely the shortfall
in the growth of $z$ over $[s,H]$. Let
\[
  \Delta(s)=\int_s^H(1-F(y))\,dy,\qquad
  \xi(s)=z(s)-\Delta(s)=z(H)-(H-s).
\]
In particular, $\xi$ increases at unit rate even when $F$ is small.

To bound the contribution of a vertex's future assignments, we would
like $f$ to decay at least as fast as the discount factor in the
forward kernel. Since $f'=-S$, it suffices to show that $f\le 2S$.
The next lemma gives this estimate on the interval where we need it.

\begin{lemma}\label[lemma]{lem:drift}
For $s\le H$ we have $f(s)\le\bigl[\Delta(s)+(1-z(s))_++1\bigr]S(s)$.
\end{lemma}

\begin{proof}
We first show that $-S'\ge FS$ between deadlines whenever $z\ge1$ and $r\ge1$. We have
$-\partial S/\partial z_i=\Pr(N-Y_i=r-1)$. The mean of $N-Y_i$ is at least $r-1$
by~\eqref{eq:mean}, so by \Cref{lem:bernoulli}\ref{it:adj} with $\nu=1$ the probabilities
$\Pr(N-Y_i=j)$ are nondecreasing in $j\le r-1$. Hence
$\Pr(N-Y_i=r-1)\ge\frac1r\Pr(N-Y_i<r)\ge\frac Sr$, and
$-S'\ge\sum_{i\in\calB}F_i\,\frac Sr\ge FS$ by~\eqref{eq:trunc}.

Now write $f(s)=\int_s^H(1-F)S+\int_s^HFS$. As $S$ is nonincreasing, the first integral is at most
$\Delta(s)S(s)$. In the second integral, the part where $z<1$ is at most $(1-z(s))_+S(s)$ because
$F=z'$. The part where $z\ge1$ is at most $S(s)$ since $FS\le-S'$ between deadlines and $S$
can only jump down.
\end{proof}

Consider the times $s\le H$ with
\begin{equation}\label{eq:region}
  \xi(s)\ge0\qquad\text{and}\qquad\Delta(s)\le1 .
\end{equation}
Since $\xi$ is increasing and $\Delta$ is nonincreasing, these times form an interval ending at $H$.
We will need the potential argument only on this interval. When
$\xi<0$, we can bound the area up to the time when $\xi$ reaches
zero by the length of that interval. When $\xi\ge0$ and $\Delta>1$,
the bounds in~\eqref{eq:tail} and \Cref{lem:drift} suffice,
as we show in \Cref{sec:finish}.

On this interval $z\ge\Delta$, so $\Delta+(1-z)_+\le1$, and \Cref{lem:drift} gives $f\le2S$. As
$f'=-S$, the function $e^{s/2}f(s)$ is nonincreasing. Setting $f(y)=0$ for $y>H$,
we obtain $f(s+y)\le e^{-y/2}f(s)$ for all $y\ge0$.

The rate $\frac12$ is exactly the discount rate of the forward kernel.
Thus the same kernel that measures the cost of advancing a vertex also bounds
how much its future assignments can contribute to covering $e$. For every $i\in e$,
\begin{equation}\label{eq:future}
  \int_s^HF_i(y)S(y)\,dy=\E[f(\max\{s,\theta_i\})]\le\E\bigl[e^{-(\theta_i-s)_+/2}\bigr]f(s)
  =(1-B_i(s))\,f(s),
\end{equation}
where $\theta_i$ now has the truncated distribution function $F_i$ and may equal $\infty$.

\subsection{A potential function between deadlines}\label{sec:potential}

Suppose first that $r\ge1$, that $F=1$ on $[s,H]$ and that no deadline occurs there.
A natural potential is the expected number $Q=\E[(r-N)_+]$ of missing vertices. A success of $Y_i$ reduces the deficit by one if and
only if the other vertices do not suffice, so
\begin{equation}\label{eq:Q}
  -Q'=\sum_{i\in\calB}F_i\,q_i,\qquad q_i:=\Pr(N-Y_i<r)\ge S .
\end{equation}
By~\eqref{eq:trunc} the right side is at least $rFS=rS$. Integrating gives $rf(s)\le Q(s)$.

When $F<1$, the bound $-Q'\ge rFS$ is too weak. We seek rates that
sum to at least $r$ on $\calB$ and are still at most one per vertex.

Recall that $\xi$ grows at unit rate and catches up with $z$ at $H$.
This suggests scaling each $z_i$ by the same factor $\xi/z$. Although
this reduces the current mass, the increase in the scaling factor
provides an additional source of growth. On the interval~\eqref{eq:region}, let
\[
  \eta=\frac\xi z,\qquad\omega=1-\eta=\frac\Delta z,\qquad\gamma_i=\eta z_i\qquad(i\in e).
\]
If $z(s)=0$, then $\xi(s)=\Delta(s)=0$. In this case $F=1$ almost everywhere on $[s,H]$ and we set $\eta=1$
there.
The scaling is used only in the analysis. The success probabilities
remain $z_i$ for $i\in\calB$.

\begin{claim}\label[claim]{cl:rates}
The scaled masses satisfy $0\le\gamma_i'\le1$ for $i\in e$ and $\sum_{i\in e}\gamma_i'\ge k$.
\end{claim}

\begin{proof}
From $\xi'=1$ and $z'=F$ we get $\eta'=(1-\eta F)/z$ when $z>0$,
and hence $\gamma_i'=\eta F_i+(1-\eta F)z_i/z$.
Both claims follow from $0\le F_i\le F$, $0\le z_i\le z$, $\sum_{i\in e}F_i\ge kF$ and
$\sum_{i\in e}z_i\ge kz$.
\end{proof}

The derivative of $Q$ involves the original rates $F_i=z_i'$ instead of $\gamma_i'$. We correct for
this by adding the removed mass $z_i-\gamma_i$, weighted with its marginal value $q_i$. The
potential is
\begin{equation}\label{eq:Psi}
  \Psi=Q+\sum_{i\in\calB}(z_i-\gamma_i)\,q_i=\eta\,Q+\omega\,r\,P,\qquad P:=\Pr(N\le r).
\end{equation}
The second expression follows from \Cref{lem:bernoulli}\ref{it:trunc}, which gives
$\sum_{i\in\calB}z_iq_i=\E[N\,\ind{N\le r}]=rP-Q$.

\begin{claim}\label[claim]{cl:dPsi}
Between deadlines, $-\Psi'\ge\sum_{i\in\calB}\gamma_i'\,S$.
\end{claim}

\begin{proof}
By~\eqref{eq:Q}, the terms $z_i'q_i$ cancel in the derivative of $\Psi$, and
\[
  -\Psi'=\sum_{i\in\calB}\bigl(\gamma_i'q_i-(z_i-\gamma_i)\,q_i'\bigr)\ge\sum_{i\in\calB}\gamma_i'q_i .
\]
The inequality holds because $z_i\ge\gamma_i$ and because $q_i$ is nonincreasing between deadlines.
The claim follows from $\gamma_i'\ge0$ and $q_i\ge S$.
\end{proof}

For $r\ge1$, \Cref{cl:rates} gives a total rate of at least $k-(k-r)=r$ on $\calB$. Thus
$-\Psi'\ge rS$, as in the case $F=1$.

\subsection{Crossing a deadline}\label{sec:deadline}

When a vertex reaches its deadline, both $\Psi$ and $r$ can drop. To integrate
$-(\Psi/r)'\ge S$ across deadlines, we would like $\Psi/r$ to decrease as well.
It can in fact increase. Take $H=s$ and suppose that $r=2$ just before time $s$.
A vertex $i$ with $z_i(s)=1/2$ becomes certain at $s$,
leaving two vertices with mass $1/4$ each.
Since $\Delta(s)=0$, we have $\Psi=Q$ on both sides of the deadline.
After the change, $\Psi$ is the probability $\frac9{16}$
of missing both remaining vertices. Before the change we need one extra success if
$i$ is absent and at most one of the other two vertices is present. Thus $\Psi/r$
increases from $\frac12(\frac9{16}+\frac12\cdot\frac{15}{16})=\frac{33}{64}$
to $\frac{36}{64}$. By continuity in $H$, the increase persists for $H$
slightly larger than $s$.

We therefore keep the individual rates in \Cref{cl:dPsi} until after integration.
A vertex whose assignments lie mostly in the future may contribute very little
before $e$ is covered. At its deadline, the drop in $\Psi$ need only pay for the
contribution of this particular vertex. To measure that contribution, we continue
to count its rate even after it has left $\calB$.

\begin{lemma}[Fixed-set invariant]\label[lemma]{lem:potential}
On the interval~\eqref{eq:region}, with $r=r(s)$,
\begin{equation}\label{eq:potential}
  r\,f(s)\le\sum_{i\in\calB(s)}\int_s^H\gamma_i'(y)\,S(y)\,dy\le\Psi(s).
\end{equation}
\end{lemma}

The set $\calB(s)$ in the sum is fixed throughout the integral. In particular, it
includes vertices with deadlines in $(s,H]$. The probability $S(y)$, on the other
hand, uses the actual requirement at time $y$. See \Cref{fig:deadlines}.

\input{fig-deadlines}

\begin{proof}
If $r=0$, all three terms vanish. Otherwise, at every time $y\in[s,H]$ the
$k-r$ vertices outside $\calB(s)$ have rate at most one each. By \Cref{cl:rates},
$\sum_{i\in\calB(s)}\gamma_i'(y)\ge r$ almost everywhere. Multiplying by $S(y)$
and integrating proves the first inequality.

We prove the second inequality backward from $H$, where all integrals vanish
and $\Psi(H)\ge0$. Between deadlines the set in the sum is constant, so the
inequality is preserved by \Cref{cl:dPsi}. We process simultaneous deadlines
one vertex at a time. Crossing the deadline of $i$ backward adds $i$ to $\calB$
and one integral to the sum. \Cref{lem:deadline-comparison} bounds this integral
by the increase in $\Psi$, completing the induction.
\end{proof}

\begin{lemma}[Deadline comparison]\label[lemma]{lem:deadline-comparison}
Suppose that at $s=d_i$ in the interval~\eqref{eq:region}, the requirement drops
from $h+1$ to $h$. Let $\Psi^-$ and $\Psi$ be the values of the potential just before
and just after the change. If~\eqref{eq:potential} holds after the change, then
\[
  \Gamma:=\int_s^H\gamma_i'(y)\,S(y)\,dy\ \le\ J:=\Psi^--\Psi .
\]
\end{lemma}

\begin{proof}
If $h=0$, then $\Gamma=0\le J$. Suppose $h\ge1$. From now on $N$, $S$, $Q$,
$P$ and $\Psi$ refer to the state just after the change, in which $i$ is no
longer counted. Write $\pi_j=\Pr(N=j)$ and let
\[
  a=z_i(s),\qquad b=B_i(s),\qquad m=1-a,\qquad L=\frac Qh,\qquad G=\frac\Psi h=\eta L+\omega P .
\]
If some vertices with deadline $s$ have yet to be processed, $S$ is an upper bound
on the actual failure probability at $s$, which suffices below.

For the normalized potential to stay nonincreasing at the deadline,
we would need $(hG+J)/(h+1)\ge G$, or equivalently $J\ge G$.
As the example at the start of this subsection shows, this can fail.

The fixed-set invariant requires only $J\ge\Gamma$. We use the
forward kernel to show that whenever $J$ falls short of $G$,
the saving $G-\Gamma$ covers this shortfall.

\paragraph{The contribution of the departing vertex.}
We have two bounds on $\Gamma$. By \Cref{cl:rates}, $\gamma_i'\le1$, so $\Gamma\le f(s)$.
Moreover, by~\eqref{eq:potential} after the change, the remaining vertices
contribute at most $hG$, while together with $i$ their total rate is at least $h+1$.
Thus $(h+1)f(s)-\Gamma\le hG$, which together with $\Gamma\le f(s)$ gives $f(s)\le G$.

The second bound uses the forward kernel. We write $\gamma_i=z_i-\omega z_i$ and integrate the second
term by parts. Since $\omega(H)=0$, $\omega z_i\ge0$ and $S$ is nonincreasing, \eqref{eq:future} yields
\[
  \Gamma\le\omega aS+\int_s^HF_i(y)S(y)\,dy\le\omega aS+(1-b)f(s).
\]
Substituting $f(s)\le(hG+\Gamma)/(h+1)$ into this bound gives
$(h+b)\Gamma\le(h+1)\omega aS+h(1-b)G$. Together with $\Gamma\le f(s)\le G$ we obtain
\begin{equation}\label{eq:save1}
  G-\Gamma\ge\frac{h+1}{h+b}\,\bigl(bG-\omega aS\bigr)_+ .
\end{equation}

\paragraph{The drop of the potential.}
Before the change, $i$ is present with probability $a$, in which case it accounts for the additional requirement.
With probability $m$ it is absent.
Thus $Q^-=Q+mP$ and $P^-=P+m\pi_{h+1}$, giving
$J=(1-\eta a)P+\omega m(h+1)\pi_{h+1}$.
We apply \Cref{lem:bernoulli}\ref{it:trunc} with $j=h$ and $j=h+1$. Since
$\E[N\ind{N\le h}]=h(P-L)$ and $\E[N]\ge hz\ge ha$, we get
\begin{equation}\label{eq:PL}
  P\ge L+zS,\qquad(h+1)\pi_{h+1}\ge haP-h(P-L)=h(L-mP).
\end{equation}
Let $\delta=L-mP$ and $\ell=\eta-\omega hm$. Then
\begin{equation}\label{eq:save2}
  G-J=\eta\delta-\omega m(h+1)\pi_{h+1}\le\ell\,\delta .
\end{equation}

\paragraph{Comparison.}
We have to show $G-J\le G-\Gamma$. If $\delta\le0$, then $G-J\le0$ by the equality in~\eqref{eq:save2},
and if $\delta>0\ge\ell$, then $G-J\le0$ by the inequality. In both cases we are done since
$\Gamma\le G$. Assume from now on that $\delta>0$ and $\ell>0$. It suffices to prove
\begin{equation}\label{eq:two}
  bG-\omega aS\ge\ell\,bL\qquad\text{and}\qquad(h+1)\,bL\ge(h+b)\,\delta ,
\end{equation}
because then~\eqref{eq:save1} and~\eqref{eq:save2} give
$G-\Gamma\ge\frac{h+1}{h+b}\,\ell\,bL\ge\ell\delta\ge G-J$.

When $F=1$ on $[s,H]$, we have $G=L$, $\ell=1$ and $G-J=\delta$.
The first inequality in~\eqref{eq:two} then holds with equality,
and the second suffices for the comparison. The first accounts
for the correction to the potential when the LP covers $e$ gradually.

We now use the deadline condition~\eqref{eq:covi}. In terms of $a$, $b$ and $m$, it reads
\begin{equation}\label{eq:ab}
  a-b\le b\,\min\Bigl\{m+\frac a3,\,2m\Bigr\}.
\end{equation}
The two terms correspond to an uncovered hyperedge missing exactly one vertex
or at least two, respectively.

\begin{claim}\label[claim]{cl:first}
$bG-\omega aS\ge\ell\,bL$.
\end{claim}

\begin{proof}
Since $P=S+\pi_h$,
\[
  bG-\omega aS-\ell bL=\omega\bigl[bP+bhmL-aS\bigr]=\omega\bigl[b(\pi_h+mhL)-(a-b)S\bigr].
\]
By~\eqref{eq:ab} it suffices to show that
\begin{equation}\label{eq:short}
  \pi_h+mhL\ge\min\Bigl\{m+\frac a3,\,2m\Bigr\}\,S .
\end{equation}
Here $hL=Q$ is the expected number of missing vertices. If $hm\ge2$, then $\delta>0$ gives
$L>mP\ge mS$, so $hL\ge2S$ and~\eqref{eq:short} holds. Let $hm<2$, and let
$\pi=\pi_{h-1}$ be the probability that exactly one vertex is missing. We apply \Cref{lem:bernoulli}\ref{it:adj} with $j=h$ and
$\nu=\min\{z,1\}\ge a$. As $1+(h-1)(1-\nu)=\nu+h(1-\nu)$ and $\nu/(\nu+h(1-\nu))$ is
increasing in $\nu$, we obtain $\pi_h\ge\frac{a}{a+hm}\,\pi\ge\frac a3\,\pi$.
With probability $S-\pi$ at least two vertices are missing, so $hL\ge\pi+2(S-\pi)$. Therefore
$\pi_h+mhL\ge(m+\frac a3)\pi+2m(S-\pi)$, which implies~\eqref{eq:short}.
\end{proof}

\begin{claim}\label[claim]{cl:second}
$(h+1)\,bL\ge(h+b)\,\delta$.
\end{claim}

\begin{proof}
By~\eqref{eq:PL}, $P\ge L+aS$, so $\delta=L-mP\le a(L-mS)$.
Since $\delta>0$, we have $L-mS>0$. By~\eqref{eq:ab} and $a\le1$,
$a(h+b)\le (h+1)b+2hmb$. Hence
\[
  (h+b)\delta
  \le (h+1)bL+mb\bigl[2h(L-mS)-(h+1)S\bigr].
\]
It remains to show that $2h(L-mS)\le(h+1)S$.

Let $\pi=\pi_{h-1}$. The quantity $h(S-L)=\E[N\ind{N<h}]$
is at least $ha(S-\pi)$ by \Cref{lem:bernoulli}\ref{it:trunc},
and at least $(h-1)\pi$ from the event $N=h-1$ alone.
These bounds give $L-mS\le a\pi\le\pi$ and
$L-mS\le L\le S-(1-1/h)\pi$, respectively.
Adding gives $2h(L-mS)\le hS+\pi\le(h+1)S$.
\end{proof}

Together the two claims prove~\eqref{eq:two} and hence $\Gamma\le J$.
\end{proof}

\subsection{Completing the proof}\label{sec:finish}

On the interval~\eqref{eq:region}, \Cref{lem:potential} reduces the
problem of bounding the remaining area $f(s)$ to one about the
distribution of $N$ at time $s$. We now compare the resulting bound
with the Poisson examples from the introduction.

\begin{proposition}\label[proposition]{prop:area}
Let $s\le H$ with $\xi=\xi(s)\ge0$, and let $r=r(s)$. Then
\[
  f(s)\le\bigl(1-e^{-(H-s)}\bigr)e^{-\xi}\ \text{ if }r=1,\qquad
  f(s)\le(1+\xi)\,e^{-2\xi}\ \text{ if }r\ge2 .
\]
\end{proposition}

\begin{proof}
Let $r=1$. For $0\le y\le H-s$, either $e$ is covered with certainty at time $s+y$, or~\eqref{eq:tail} gives
$S(s+y)\le e^{-z(s+y)}\le e^{-\xi(s+y)}=e^{-\xi-y}$. Integrating over $0\le y\le H-s$ proves the bound.

Let $r\ge2$ and $\Delta(s)\le1$. By \Cref{lem:potential} and~\eqref{eq:Psi},
\begin{equation}\label{eq:normalized}
  f(s)\le\frac\Psi r=\E\Bigl[\Bigl(\eta\,\frac{r-N}r+\omega\Bigr)\ind{N\le r}\Bigr]
  =\E\Bigl[\Bigl(1-\frac{\eta N}r\Bigr)\ind{N\le r}\Bigr]\le\E\biggl[\Bigl(1-\frac{\eta N}r\Bigr)_+\biggr] .
\end{equation}
We bound the last expectation by replacing the independent variables $\eta Y_i$
one at a time by independent Poisson variables of the same means.
To see why the expectation can only increase, fix all other summands.
As a function of the remaining summand, the positive part in~\eqref{eq:normalized}
is convex. It lies below its chord on $[0,1]$, where $\eta Y_i$ takes its values,
and above the extension of this chord at every nonnegative integer.

The resulting Poisson sum has mean $\eta\,\E[N]\ge r\eta z=r\xi$. Reducing its
mean to $r\xi$ can only increase the expectation, since the function is
nonincreasing. Write the resulting variable
as $Z_1+\dots+Z_r$ with independent $Z_j\sim\Pois(\xi)$. The average of the $Z_j$ is the average of all
pairwise averages, so by Jensen's inequality
\[
  f(s)\le\E\biggl[\Bigl(1-\frac{Z_1+\dots+Z_r}r\Bigr)_+\biggr]\le\E\biggl[\Bigl(1-\frac{Z_1+Z_2}2\Bigr)_+\biggr]
  =(1+\xi)e^{-2\xi} .
\]

Finally, let $r\ge2$ and $\Delta=\Delta(s)>1$. Then $z(s)=\xi+\Delta>1$, and \Cref{lem:drift}
and~\eqref{eq:tail} give
\[
  f(s)\le(1+\Delta)\,S(s)\le\tfrac12(1+\Delta)(\xi+\Delta)\,e^{-2(\xi+\Delta-1)} .
\]
The logarithmic derivative of the right side with respect to $\Delta$ is
$\frac1{1+\Delta}+\frac1{\xi+\Delta}-2<0$. Evaluating the right side at
$\Delta=1$ therefore gives the upper bound $(1+\xi)e^{-2\xi}$.
\end{proof}

The bound for $r\ge2$ is the area~\eqref{eq:intro-area} of the example in the introduction, in which two units
of mass are spread over many vertices of a hyperedge with requirement two.

\begin{proof}[Proof of \Cref{lem:single}]
Let $X=X_e=z(H)$ and $s=H-t$, so that $\xi(s)=X-t$.

\ref{it:s1} If $\xi(s)\ge0$, then $f(s)\le e^{-\xi(s)}$ by \Cref{prop:area}, since
$(1+\xi)e^{-2\xi}\le e^{-\xi}$ and $f(s)=0$ if $r=0$. If $\xi(s)<0$, then $\xi$ reaches zero
at time $s-\xi(s)\le H$. The area before this time is at most $-\xi(s)$, and the area after it is at most
one. Together this is $\Lambda(\xi(s))$.

\ref{it:s2} For $X\le1$ there is nothing to show. For $X\ge1$, \eqref{eq:tail} in the state just before $H$
gives $\Pr(T_e\ge H)\le\max\{e^{-X},\frac12Xe^{-2(X-1)}\}$. Both functions are convex for $X\ge1$, their maximum
is at most $1$ at $X=1$, and it equals $e^{-X}$ for $X\ge2$. As $1+t_0>2$, the maximum is bounded by the chord
that defines $\psi_0$ on $[1,1+t_0]$ and by $e^{-X}$ beyond.

\ref{it:s3} For $X\le1$ the area is at most $t_0$. Let $X\ge1$ and $\xi=X-t_0$. Let $\Lambda_2(y)=(1+y)e^{-2y}$ for
$y\ge0$ and $\Lambda_2(y)=1-y$ for $y<0$. This function is convex and decreasing. For $\xi\ge0$ we use
\Cref{prop:area}, where $1-e^{-t_0}=\frac34$, and for $\xi<0$ part~\ref{it:s1}. In all cases
\[
  f(H-t_0)\le M(X):=\max\bigl\{\Lambda_2(X-t_0),\,\tfrac34\Lambda(X-t_0)\bigr\}.
\]
The function $M$ is convex with $M(1)=t_0$. For $X\ge1+t_0$ we have $\xi\ge1$ and
$(1+\xi)e^{-\xi}\le\frac2e<\frac34$, so $M(X)=\frac34e^{-\xi}=3e^{-X}$. On $[1,1+t_0]$ the
function $M$ is bounded by its chord, which is $\psi_1$.
\end{proof}

Together with \Cref{app:aggregate}, this completes the proof of
\Cref{lem:cover} and hence of \Cref{thm:random}.

%% file: fig-deadlines.tex
\begin{figure}[htbp]
\centering
\begin{tikzpicture}[bkrplot,x=1cm,y=.54cm]
  \foreach \x/\a in {0/s,3.75/d_i,7.2/d_j,10.8/H}{
    \draw[guide!80,thin] (\x,-.30)--(\x,2.37);
    \node[lab,below] at (\x,-.30) {$\a$};
  }
  \foreach \y/\k/\x in {2/i/3.75,1/j/7.2,0/v/10.8}{
    \node[lab,left,xshift=-3pt] at (0,\y) {$\k$};
    \draw[data,ocean] (0,\y)--(\x,\y);
    \fill[ocean] (0,\y) circle (1.4pt);
  }
  \foreach \y/\x in {2/3.75,1/7.2}{
    \draw[data,ember,dash pattern=on 3pt off 2.4pt] (\x,\y)--(10.8,\y);
    \fill[ember] (\x,\y) circle (2.15pt);
  }
  \node[lab,ocean,above] at (1.875,2.4) {Before the deadline};
  \node[lab,ember,above] at (7.275,2.4) {Rate retained after the deadline};
\end{tikzpicture}
\caption{The sum in~\eqref{eq:potential} uses the vertices in $\calB(s)$.
It retains the rates of $i$ and $j$ after their deadlines (dashed).
The failure probability $S(y)$ uses the actual residual requirement at time $y$.}
\label{fig:deadlines}
\end{figure}
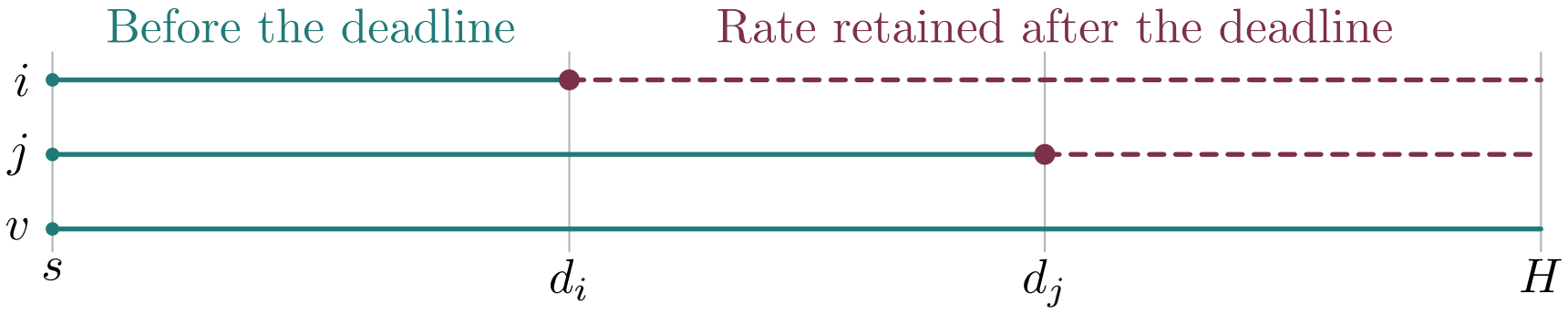

%% file: 70-conclusion.tex
\section{Concluding remarks}\label{sec:conclusion}
The factor of four for GMSSC matches the hardness for MSSC. For MSSC,
the greedy algorithm of~\cite{FLT04} also achieves this factor. It would be
interesting to find a combinatorial algorithm with the same guarantee for GMSSC.
Our bidirectional kernel can be used with any relaxation that assigns jobs or vertices
fractionally over time. Natural candidates for further applications are covering and scheduling problems in which
some assignments should be completed earlier than independent rounding would complete them.

\paragraph{AI Disclosure.}
We worked closely with ChatGPT (specifically GPT-5.6 Sol, GPT-6 Astra, and GPT-6.2 Astra) throughout this project, including in exploring algorithmic ideas and developing proofs. 
The authors finally obtained the 4-approximation on Dec 03, 2026.
Here is a brief account of how we arrived at the factor of~$4$.

We started with the kernel rounding framework of Bansal et al.\ and Bhangale and Zhang. Our initial idea was simply to find a better kernel. We left the kernel unspecified, described it through its cumulative function, and expressed the approximation guarantee as a functional to be minimized over a suitably chosen class of functions. Working with GPT-5.6 Sol, we obtained a $4.3485$-approximation, along with a barrier of roughly $4.3453$ for this approach relative to the LP. This prompted us to look beyond kernel design. Together with GPT-5.6 Sol, we developed a stronger LP that explicitly keeps track of which vertices contribute to covering a hyperedge at a given time, and a correlated version of $\alpha$-point rounding that preserves the individual marginals. This eventually led to a $4.2248$-approximation.

As we explored the problem further, we noticed that randomized rounding works particularly well when a hyperedge has many interchangeable vertices to choose from. Things get trickier when covering a hyperedge relies heavily on a few almost indispensable vertices. A single unlucky vertex can then substantially delay the coverage of the entire hyperedge. This led us to explore deadline-based rounding. In addition to the usual independent $\alpha$-points, we gave each vertex a deterministic deadline based on its LP assignment, taking the earlier of its $\alpha$-point and its deadline as its tentative time. Of course, bringing a vertex forward may delay the coverage of other hyperedges. Figuring out how to design the deadlines and analyze this trade-off became a central part of our subsequent work. Working with GPT-6 Astra, we obtained a $4.098$-approximation, and further work along this line brought the ratio down to~$4.0005$. The deadline mechanism remained a core ingredient of our eventual $4$-approximation, but the last $0.0005$ turned out to be much harder than we had expected. One persistent difficulty was that many vertices could reach their deadlines at once, making it hard to translate
tentative cover times into actual cover times without losing something.

The final breakthrough came through our collaboration with GPT-6.2
Astra. The key realization was that we could sidestep this difficulty
by turning the accounting around. We charged each vertex the total
weight still uncovered just before it was scheduled and used the
remaining uncovered weight in the LP as our new measure of time.
This allowed us to compare the expected charge of each vertex directly
with its own LP cost, regardless of how many other vertices shared
its deadline. Together with a sharper analysis of the expected waiting time after any given cutoff, which finally gave us a polynomial $4$-approximation.

At that stage, however, we were far from satisfied with the result. The initial version produced by GPT was extremely complicated, difficult
to follow, and relied heavily on computer-assisted verification.%
\footnote{We have archived the initial manuscript and the verification
code at \url{https://github.com/Ericlalalll/GMSSC}.}
Even the rounding rule itself was rather mysterious to us. We spent many more rounds working with ChatGPT to simplify both the algorithm and its analysis, eventually returning to the standard knapsack-cover LP and obtaining an entirely analytic proof. Perhaps more importantly, in trying to understand what really made the algorithm work, we came up with the idea of \emph{bidirectional kernel rounding} (BKR) and rebuilt the paper around it. The BKR perspective allowed us to capture the tension between local
coverage and global cost through two opposing constraints on a single
threshold function. From these two constraints, we could actually
derive the once rather mysterious rounding rule, and we rebuilt
the entire analysis around them. We also used Claude 5.5 Opus to polish our writing.

%% file: 99-appendix.tex
\section{A lower bound for common linear kernels}\label[appendix]{app:linear}

Write the assignment of $v$ as a column vector $x_v=(x_{v,1},\ldots,x_{v,n})^\top$.
A \emph{common linear kernel} applies the same nonnegative matrix $K$ to
each vertex, giving $z_v=Kx_v$. Each vertex independently draws $\alpha_v$
uniformly from $(0,1)$ and takes the first slot $t$ with
$\sum_{j\le t}z_{v,j}\ge\alpha_v$ as its tentative time, or $\infty$ if
there is no such slot. We sort by tentative time, breaking ties uniformly
at random. As in~\cite{BBFT21}, $K(t,t')$ may be positive for $t'>t$.
The choice of $K$ may depend on the instance and the LP solution, and
precedes the random draws.

\begin{theorem}\label{thm:linear}
For every $\eps>0$ there is an instance of weighted GMSSC with all requirements equal to two such that, for
every optimal solution of the relaxation in \Cref{sec:prelim} and every common linear kernel,
\[
  \frac{\E[\cost(\sigma)]}{\OPT}\ \ge\ \Bigl(\sqrt{1-e^{-1}}+2e^{-1/2}\Bigr)^2-\eps .
\]
The constant is approximately $4.03255$.
\end{theorem}

We use linearity only through~\eqref{eq:proportional}. We construct groups of main hyperedges with one shared vertex per group and $m$ private vertices per main hyperedge. Auxiliary edges force every optimal LP solution to assign each private vertex at least $1/m$ of the mass assigned to the shared vertex in every slot. Advancing the shared vertex
then advances many private vertices, delaying the coverage of hyperedges in other groups.

\subsection{The instance}

Let $G,B\ge2$ and $m\ge4$ be integers. There are $G$ disjoint groups. Group $r$ contains a shared vertex $a_r$ and $B$
\emph{main} hyperedges of weight $r^{-2}$. Each main hyperedge consists of $a_r$ and its own set of $m$ private
vertices. In addition, the private vertices of each main hyperedge are connected by a cycle, whose edges are hyperedges of size two with a
common small weight $\zeta>0$. All requirements are two.

Consider the ordering that processes the groups in order, placing $a_r$ and then one private vertex of each main
hyperedge of group $r$, and appends the remaining vertices at the end. The main hyperedges of group $r$ are covered by position $r(B+1)$. If $\zeta$ is
small enough, then
\begin{equation}\label{eq:optlin}
  \OPT\le B(B+1)\sum_{r=1}^G\frac1r+1 .
\end{equation}

\begin{lemma}\label[lemma]{lem:columns}
For sufficiently small $\zeta$, every optimal LP solution has identical columns within each private set and satisfies $x_{a_r,t}\le m\,x_{v,t}$ for all $t$, all $r$ and
every private vertex $v$ of group $r$.
\end{lemma}

\begin{proof}
First minimize the cost of the main hyperedges alone. Fix a prefix of the schedule. For group $r$, let $Z$ be the sum of the covered fractions of
its main hyperedges, let $P$ be the total mass of its private vertices, and let $A$ be the mass of $a_r$. Applying~\eqref{eq:kc} to each main
hyperedge with the set $\{a_r\}$ and with the empty set, and summing, gives $P\ge Z$ and $P+BA\ge2Z$. Combining these with
weights $1-\frac1B$ and $\frac1B$, we get
\begin{equation}\label{eq:cap}
  P+A\ge\Bigl(1+\frac1B\Bigr)Z .
\end{equation}
Each group has $Z\le B$, and in every group each unit of $Z$ requires capacity at least $1+\frac1B$. Hence the weighted covered fraction at any prefix is at most the value
obtained by filling the groups in order of decreasing weight. These bounds are attained simultaneously for all prefixes. Give
group $r$ a block of $B+1$ slots, in which the prefix of $a_r$ and the covered fraction of each main hyperedge of the group grow at rate $\frac1{B+1}$, and in which the same rate is
distributed evenly over each private set. After the blocks, assign the remaining private mass. This satisfies~\eqref{eq:kcmin} and has unit load.

The objective is a constant minus the sum of the weighted covered fractions over all prefixes, so every solution that is optimal for the main
hyperedges attains the bound at every prefix. The weights $r^{-2}$ are strictly decreasing. Therefore $Z$ is determined for each group and each prefix, and during the blocks~\eqref{eq:cap}
is tight, which forces $P=Z=BA$. For a main hyperedge $e$ with covered fraction $y_e$ and private mass $P_e$, the
inequalities $P_e\ge y_e$ and $P_e+A\ge2y_e$ sum up to equalities over the group, so $P_e=y_e=A$.

Among these solutions, consider the ones that minimize the cost of the cycle edges. By~\eqref{eq:kc}, the maximum covered fraction of a cycle edge
$\{i,j\}$ at the start of slot $t$ is $\min\{x_{i,<t},x_{j,<t}\}$. Summing these minima around a cycle gives
\[
  \sum_ix_{i,<t}-\frac12\sum_{\{i,j\}}|x_{i,<t}-x_{j,<t}| .
\]
The total private mass over all groups is determined at every prefix, since the prefixes of the shared vertices are
determined. By symmetry and convexity, averaging the columns within each private set preserves optimality for the main hyperedges and makes all differences vanish. Hence every
solution that is optimal in this second stage has identical columns within each private set. The LP polytope has finitely many
vertices, so for sufficiently small positive rational $\zeta$ the optimal solutions of the LP are exactly the solutions of this two-stage problem.

During the block of group $r$, each of the $m$ private vertices of $e$ thus receives a $\frac1m$ fraction of the increase of $P_e=A$, that is,
$x_{a_r,t}=m\,x_{v,t}$. Before the block, $A=0$, and afterward $x_{a_r,t}=0$.
\end{proof}

\subsection{The cover time of a main hyperedge}

Fix an optimal LP solution and a common linear kernel. By \Cref{lem:columns}, the distribution functions $\Phi_a$ and $\Phi_e$ of
the tentative times of the shared vertex and of a private vertex of $e$ satisfy
\begin{equation}\label{eq:Hae}
  \Phi_a\le\min\{1,\,m\,\Phi_e\}.
\end{equation}
We implement the random tie-breaking by attaching independent uniform keys, and we represent the pairs of tentative time and key by points of the real line in an
order-preserving way such that all marginal distributions are continuous. For instance, if $\Phi$ is the average of the
distribution functions of all vertices, we can map a tentative time $t$ with key $c\in(0,1)$ to $\Phi(t^-)+c\,(\Phi(t)-\Phi(t^-))$, including the possible atom at infinity. Within a tied slot the distribution functions interpolate
linearly, so~\eqref{eq:Hae} is preserved.

For a main hyperedge $e$ and $0<y<m$, let $h_e(y)=\Phi_e^{-1}(y/m)$, using the generalized inverse. A private vertex of $e$ has tentative time $h_e(\mathcal U)$ with $\mathcal U$ uniform on
$(0,m)$. For $\mathcal U_0$ uniform on $(0,1)$, the distribution function of $h_e(\mathcal U_0)$ is $\min\{1,m\Phi_e\}$. By~\eqref{eq:Hae}, the time of the shared vertex stochastically dominates $h_e(\mathcal U_0)$. By independence,
$T_e$ stochastically dominates $h_e(\mathcal W)$, where $\mathcal W$ is the second smallest of $\mathcal U_0$ and $m$ independent uniform variables on $(0,m)$. With $\mu_s=1-\frac sm$, counting zero
or one success gives
\begin{equation}\label{eq:W2}
  \Pr(\mathcal W>s)=\begin{cases}\mu_s^m+s(1-s)\,\mu_s^{m-1},&0\le s\le1,\\\mu_s^m,&1<s\le m.\end{cases}
\end{equation}

\begin{lemma}\label[lemma]{lem:Y}
Let $\mu=1-\frac1m$. The variable $\mathcal W$ stochastically dominates the variable $\mathcal Y$ with density
\begin{equation}\label{eq:fdens}
  \phi(s)=\begin{cases}1-\mu^m,&0<s\le1,\\(1-\frac sm)^{m-1},&1<s<m.\end{cases}
\end{equation}
\end{lemma}

\begin{proof}
Let $\Phi_{\mathcal W}$ be the distribution function of $\mathcal W$. On $[1,m]$ the two distribution functions agree. On $[0,1]$ we have to show $\Phi_{\mathcal W}(s)\le s\,\Phi_{\mathcal W}(1)$, for which it is enough that
$\Phi_{\mathcal W}(s)/s$ is nondecreasing, that is, $D(s)=s\,\Phi_{\mathcal W}'(s)-\Phi_{\mathcal W}(s)\ge0$. From~\eqref{eq:W2},
\[
  \Phi_{\mathcal W}'(s)=s\,\mu_s^{m-2}\Bigl(3-\frac1m-\Bigl(1+\frac1m\Bigr)s\Bigr).
\]
All factors have concave logarithms, so $\Phi_{\mathcal W}'$ first increases and then possibly decreases on $(0,1)$. Since $D'=s\,\Phi_{\mathcal W}''$, the
minimum of $D$ on $[0,1]$ is attained at an endpoint. Taking the left derivative at one, we have $D(0)=0$ and
$D(1)=2\mu^{m-1}-(1-\mu^m)=(2+\mu)\mu^{m-1}-1>0$, because $\mu^{m-1}>e^{-1}$ and $2+\mu\ge\frac{11}4>e$.
\end{proof}

\subsection{Counting pairs of hyperedges}

Consider main hyperedges $e$ and $j$ from different groups. The $m$ private vertices of $j$ are independent of $T_e$. The expected number of them that precede the
covering vertex of $e$, multiplied by $w_e$, is at least
\[
  w_e\,m\Pr\bigl(h_j(\mathcal U)<h_e(\mathcal Y)\bigr)=\int_0^m\!\!\int_0^mw_e\,\phi(s)\,\ind{h_j(y)<h_e(s)}\,dy\,ds .
\]
Adding the corresponding term with the roles of $e$ and $j$ exchanged, and using that for almost every $(s,y)$ one of
$h_j(y)<h_e(s)$ and $h_e(s)<h_j(y)$ holds, the pair contributes at least
\begin{equation}\label{eq:pair}
  \int_0^m\!\!\int_0^m\min\{w_e\,\phi(s),\,w_j\,\phi(y)\}\,dy\,ds
\end{equation}
to $\E[\cost(\sigma)]$. This bound does not depend on the kernel. Since each private vertex belongs to a single main hyperedge, the contributions of
all pairs can be added.

\begin{lemma}\label[lemma]{lem:squares}
For $0\le\alpha,\gamma\le1$,
\[
  \frac12\sum_{\substack{1\le r,\ell\le G\\r\ne\ell}}\min\Bigl\{\frac\alpha{r^2},\frac\gamma{\ell^2}\Bigr\}
  \ge\sqrt{\alpha\gamma}\,\log G-\sqrt\alpha-\sqrt\gamma-\sqrt{\alpha\gamma}.
\]
\end{lemma}

\begin{proof}
Write the minimum as $\int_0^1\ind{v\le\alpha/r^2}\ind{v\le\gamma/\ell^2}\,dv$ and restrict the integral to $v\ge G^{-2}$. For such $v$ the number of
pairs $(r,\ell)$, including $r=\ell$, is $\lfloor\sqrt{\alpha/v}\rfloor\lfloor\sqrt{\gamma/v}\rfloor\ge\frac{\sqrt{\alpha\gamma}}v-\frac{\sqrt\alpha+\sqrt\gamma}{\sqrt v}$.
Integrating over $[G^{-2},1]$ gives at least $2\sqrt{\alpha\gamma}\log G-2(\sqrt\alpha+\sqrt\gamma)$. The pairs with $r=\ell$ contribute at most
$\min\{\alpha,\gamma\}\sum_rr^{-2}\le2\sqrt{\alpha\gamma}$. Subtracting this and dividing by two proves the claim.
\end{proof}

\begin{proof}[Proof of \fullref{thm:linear}{Theorem~A.1}]
There are $B^2$ pairs of main hyperedges for each pair of groups, and~\eqref{eq:pair} is symmetric under exchanging the groups together with $s$ and $y$. Let
$I_m=\int_0^m\sqrt{\phi(s)}\,ds$. Applying \Cref{lem:squares} with $\alpha=\phi(s)$ and $\gamma=\phi(y)$ and integrating over $s$ and $y$, we obtain
\[
  \E[\cost(\sigma)]\ge B^2\bigl[(\log G-1)\,I_m^2-2m\,I_m\bigr].
\]
Dividing by the upper bound in~\eqref{eq:optlin} and letting $G\to\infty$ for fixed $m$ and $B$ gives a limiting lower bound of $\frac B{B+1}I_m^2$ on the ratio. Moreover,
\[
  I_m=\sqrt{1-\mu^m}+\int_1^m\Bigl(1-\frac sm\Bigr)^{\!(m-1)/2}ds=\sqrt{1-\mu^m}+\frac{2m}{m+1}\,\mu^{(m+1)/2}
  \longrightarrow\sqrt{1-e^{-1}}+2e^{-1/2}
\]
as $m\to\infty$. Choosing $m$, then $B$, then $G$ large enough and finally $\zeta$ small enough proves the theorem.
\end{proof}

By the Cauchy--Schwarz inequality, $\sqrt{1-e^{-1}}=\bigl(\int_0^1e^{-s}ds\bigr)^{1/2}>\int_0^1e^{-s/2}ds$, and
$2e^{-1/2}=\int_1^\infty e^{-s/2}ds$. The constant in \fullref{thm:linear}{Theorem~A.1} is therefore strictly larger than
$\bigl(\int_0^\infty e^{-s/2}ds\bigr)^2=4$. The difference comes from the initial period in which the shared vertex may
still be missing.

\section{A deterministic strongly polynomial algorithm}\label[appendix]{app:deterministic}

In this appendix we prove \Cref{thm:main}. We solve the relaxation in strongly polynomial time, replace the logarithmic time axis by a grid of
polynomial size on which~\eqref{eq:alg} becomes a comparison of rational numbers, and fix the random choices by the method of conditional expectations.

\subsection{Solving the relaxation}

For every incidence $v\in e$ and every $t$, we introduce a variable $y_{e,v,t}\ge0$ with
\[
  y_{e,v,t}\le x_{v,<t},\qquad y_{e,v,t}\le x_{e,<t},\qquad\sum_{v\in e}y_{e,v,t}\ge k_e\,x_{e,<t} .
\]
Choosing each $y_{e,v,t}$ as large as possible shows that this is equivalent to~\eqref{eq:kcmin} and hence to~\eqref{eq:kc}. The resulting linear program has polynomial size, and its
constraint matrix has integer entries of absolute value at most $n$. Tardos' algorithm~\cite{Tar86} solves it in strongly polynomial time.

\subsection{Rounding on a grid}

Let $M=32n$ and $\delta=W/M^2$. We round each label up to the nearest point of the grid
\[
  \{q_j=j\delta:\ M\le j\le M^2\},
\]
where labels below $q_M$ become $q_M$. No label increases by more than $W/M$. In this appendix, $\rho_i$ denotes the rounded label. \Cref{lem:labels} remains valid with
\begin{equation}\label{eq:roundlp}
  \sum_v\E[\rho_v]\le\LP-\frac W2+n\cdot\frac W{32n}=\LP-\frac{15}{32}W
\end{equation}
in place of part~\ref{it:lp}. Rounding up can only decrease the mass in $[0,q]$, preserving part~\ref{it:cap}. The rounded label is still nonincreasing in LP time, so labels at least $q$ still correspond to the same time prefix for all vertices and hyperedges, as required in part~\ref{it:kc}. Since the arguments in \Cref{sec:guarantee,sec:single}
use only these three properties, they apply to the rounded labels. The masses $p_{v,j}=\Pr(\rho_v=q_j)$ are rational and can be computed from the LP solution by linear interpolation.

At the grid times $s_j=-2\log q_j$ we have
\[
  A_v(s_j)=2\sum_{\ell>j}p_{v,\ell}\log\frac\ell j,\qquad B_v(s_j)=\sum_{\ell<j}p_{v,\ell}\Bigl(1-\frac\ell j\Bigr).
\]
We replace the logarithms by harmonic sums and define
\[
  \hat A_v(j)=2\sum_{\ell>j}p_{v,\ell}\sum_{i=j+1}^\ell\frac1i .
\]
The algorithm scans the indices $j=M^2,M^2-1,\dots,M$ and stops at the first $j$ with
\begin{equation}\label{eq:scan}
  \hat A_v(j)\ge\min\Bigl\{\alpha_v,\ \tfrac32B_v(s_j),\ \tfrac{1+B_v(s_j)}2\Bigr\} .
\end{equation}
It stops at the latest at $j=M$, where $B_v(s_M)=0$. Let $\hat\tau_v=s_j$ for the index $j$ at which it stops. The vertices are ordered by decreasing index.

\begin{lemma}\label[lemma]{lem:delay}
Let $\tau_v$ be the tentative time of \Cref{alg:bkr} for the rounded labels and the same $\alpha_v$, and let $\eps_0=2\log(1+\frac2M)$. Then $\tau_v\le\hat\tau_v\le\tau_v+\eps_0$.
\end{lemma}

\begin{proof}
From $\sum_{i=j+1}^\ell\frac1i\le\log\frac\ell j\le\sum_{i=j}^{\ell-1}\frac1i$ we get $\hat A_v(j)\le A_v(s_j)$ for all $j$ and $A_v(s_j)\le\hat A_v(j-1)$ for $j>M$. The first
inequality implies $\tau_v\le\hat\tau_v$.

Let $q^*=e^{-\tau_v/2}$. We have $q_M\le q^*\le q_{M^2}$, because~\eqref{eq:alg} holds at $q_M$, where $B_v=0$, and fails for $q>q_{M^2}=W$, where $A_v=0$ and $B_v>0$. Let $j=\lfloor q^*/\delta\rfloor$. Then $s_j\ge\tau_v$, so
\eqref{eq:alg} holds at $s_j$. If $j>M$, then $\hat A_v(j-1)\ge A_v(s_j)$ and $B_v(s_{j-1})\le B_v(s_j)$, so the scan stops at $j-1$ or earlier. Hence
\[
  \hat\tau_v-\tau_v\le2\log\frac{q^*}{q_{j-1}}\le2\log\frac{j+1}{j-1}\le2\log\Bigl(1+\frac2M\Bigr) .
\]
If $j=M$, then $\hat\tau_v-\tau_v\le2\log\frac{q^*}{q_M}\le2\log(1+\frac1M)$.
\end{proof}

Let $\hat T_{e,-v}$ be defined as in the proof of \Cref{lem:vertexcost} for the times $\hat\tau$. By~\eqref{eq:pred}, the cost of the resulting ordering is at most
\begin{equation}\label{eq:Chat}
  \hat C=W+\sum_{e\in E}\sum_{v\in V}w_e\,\ind{\hat\tau_v\le\hat T_{e,-v}} .
\end{equation}

\begin{lemma}\label[lemma]{lem:gridcost}
$\E[\hat C]\le4\,\LP-\frac58W$.
\end{lemma}

\begin{proof}
By \Cref{lem:delay}, every order statistic is delayed by at most $\eps_0$, and no vertex becomes earlier. With $T_{e,-v}$, $T_e$, $U$ and the independent copy $\tau_v'$ defined for the times $\tau$,
\[
  \Pr(\hat\tau_v\le\hat T_{e,-v})\le\Pr(\tau_v\le T_{e,-v}+\eps_0)=\Pr(\tau_v'-\eps_0\le T_{e,-v})\le\Pr(\tau_v'-\eps_0\le T_e) .
\]
Hence $\E[\hat C]\le W+\sum_v\E[U(\tau_v'-\eps_0)]$. Multiplying the label $\rho_v$ by $e^{\eps_0/2}=1+\frac2M$ shifts $\theta_v$ by $-\eps_0$. Since $A_v$ and $B_v$ depend only on the differences
$s-\theta_v$, the time $\tau_v'-\eps_0$ is distributed like the tentative time of a vertex with label $(1+\frac2M)\rho_v$. \Cref{lem:column} holds for arbitrary bounded labels and a fixed function $U$, and
\Cref{lem:cover} bounds $U$ for every endpoint $H$. As in the proof of \Cref{thm:random}, we get
$\E[U(\tau_v'-\eps_0)]\le4(1+\frac2M)\E[\rho_v]$. Using~\eqref{eq:roundlp} and $\LP\le nW$,
\[
  \E[\hat C]\le W+4\Bigl(1+\frac2M\Bigr)\Bigl(\LP-\frac{15}{32}W\Bigr)\le4\,\LP-\frac78W+\frac{8nW}{32n}=4\,\LP-\frac58W .\qedhere
\]
\end{proof}

\subsection{Fixing the random choices}

By~\eqref{eq:scan}, the probability that the scan of $v$ has stopped by index $j$ is $\hat A_v(j)$ before the first index at which $\hat A_v(j)\ge g(B_v(s_j))$, and one from this
index on. This gives an explicit rational distribution of $\hat\tau_v$ on $O(n^2)$ indices, and these distributions are independent.

We fix the vertices one at a time. For the next vertex, we choose an index of positive probability that minimizes the conditional expectation of $\hat C$. The conditional expectation never increases,
so the final ordering has cost at most $4\,\LP-\frac58W\le4\,\LP-\frac12W$.

To evaluate the conditional expectation of a term of~\eqref{eq:Chat}, condition on $\hat\tau_v=s_j$ and let $k'=k_e-\ind{v\in e}$. The event $\hat\tau_v\le\hat T_{e,-v}$ occurs if and only if fewer than $k'$ of
the vertices $u\in e\setminus\{v\}$ satisfy $\hat\tau_u<s_j$. If $k'=0$, it does not occur. Otherwise, let $p_u=\Pr(\hat\tau_u<s_j)$, which is $0$ or $1$ for vertices that have already been fixed. The probability of the event is the sum of the coefficients of degree less than $k'$ in
the polynomial $\prod_{u\in e\setminus\{v\}}(1-p_u+p_uy)$. Averaging over $j$ and summing over $e$ and $v$ gives the conditional expectation in polynomially many arithmetic
operations.

The harmonic sums have denominators dividing $(M^2)!$, the masses $p_{v,j}$ are obtained from the LP solution and the weights by linear interpolation within each slot, and
each product in the conditional expectation uses at most one probability per vertex. A common denominator is obtained by multiplying the denominators of all grid probabilities and weights. Thus all intermediate numbers have polynomial encoding length. This proves \Cref{thm:main}.\qed

\section{Proof of Lemma~\ref*{lem:cover}}
\label[appendix]{app:aggregate}% Retain the original cross-references to the aggregation argument.

By~\eqref{eq:expand} and \Cref{lem:single}, it suffices to bound the weighted
sums of $\Lambda(X_e-t)$, $\psi_0(X_e)$ and $\psi_1(X_e)$ over all hyperedges,
where $X_e$ is defined in~\eqref{eq:Xe}.

\subsection{Optimizing over the label distributions}

The label distributions of the hyperedges can be complicated, but by
\Cref{lem:labels}\ref{it:cap} they satisfy the capacity constraint
$\sum_e w_e\Pr(\rho_e\le q)\le q$. We keep only this constraint and ask how large
$\sum_e w_e\psi(X_e)$ can be. If $\psi$ is convex, Jensen's inequality allows
us to consider each label separately. This suffices for the area bound in
\Cref{lem:single}\ref{it:s1}. Both $\psi_0$ and $\psi_1$ are constant on $[0,1]$
and convex on $[1,\infty)$, but neither is convex on the whole domain.
Combining small labels with larger ones can therefore increase the objective,
as long as their average transformed mass does not exceed one. This suggests
pooling the smallest labels until their average transformed mass reaches one
and treating the remaining labels separately. The next lemma shows that this
is optimal.

\begin{lemma}\label[lemma]{lem:extremal}
Let $\psi\colon[0,\infty)\to[0,\infty)$ be nonincreasing, constant on $[0,1]$ and convex on
$[1,\infty)$. Let $\lambda>1$ be the solution of
\begin{equation}\label{eq:lambda}
  \frac1\lambda\int_0^\lambda2\log_+q\,dq=1,\qquad\text{equivalently}\qquad
  \lambda(3-2\log\lambda)=2 .
\end{equation}
If $\sum_ew_e\Pr(\rho_e\le q)\le q$ for all $q>0$, then
\begin{equation}\label{eq:extremal}
  \sum_ew_e\,\psi\bigl(\E[2\log_+\rho_e]\bigr)\le\lambda\,\psi(1)+\int_\lambda^\infty\psi(2\log q)\,dq .
\end{equation}
\end{lemma}

\begin{proof}
Let $x(q)=2\log_+q$. The average of $x$ over $(0,\lambda]$ is $2\log\lambda-2+2/\lambda$, which is
increasing in $\lambda>1$, vanishes at $\lambda=1$ and is unbounded, so $\lambda$ is well defined. By~\eqref{eq:lambda}, $x(\lambda)>1$.
Let $\hat\psi$ coincide with $\psi$ on $[x(\lambda),\infty)$, and on $[0,x(\lambda)]$ let it be the affine function
through the points $(1,\psi(1))$ and $(x(\lambda),\psi(x(\lambda)))$. Since $\psi$ is convex on $[1,\infty)$ and
constant on $[0,1]$, the function $\hat\psi$ is convex, nonincreasing, and $\hat\psi\ge\psi$.
By Jensen's inequality,
\[
  \sum_ew_e\,\psi(\E[x(\rho_e)])\le\sum_ew_e\,\hat\psi(\E[x(\rho_e)])\le\sum_ew_e\,\E[\hat\psi(x(\rho_e))]
  \le\int_0^\infty\hat\psi(x(q))\,dq .
\]
The last step uses that $\hat\psi\circ x$ is nonincreasing, so its superlevel sets are initial
intervals, to which the capacity constraint applies. On $(0,\lambda]$ the function $\hat\psi$ is
evaluated in its affine part, and $x(q)$ has average one, so this part of the integral equals
$\lambda\hat\psi(1)=\lambda\psi(1)$.
\end{proof}

The bound is tight for the relaxed problem. One hyperedge of weight $\lambda$ with label uniform
on $(0,\lambda]$, together with infinitesimal hyperedges with single labels $q>\lambda$, attains it in
the limit. This family does not depend on $\psi$. Evaluating the average
in~\eqref{eq:lambda} at $3.3$ and $10/3$ gives $3.3<\lambda<10/3$.
Since $3.3^2>4e$, we have $2\log q>1+t_0$ for every $q>\lambda$.
Thus only the exponential parts of $\psi_0$ and $\psi_1$ enter the integral
in~\eqref{eq:extremal}.

\subsection{Completing the proof}

Divide all labels and all hyperedge weights by $q_H$. This preserves the
capacity constraint, and~\eqref{eq:Xe} becomes $X_e=\E[2\log_+\rho_e]$.
In~\eqref{eq:expand} the factor $q_H$ disappears.

\emph{The bounds on $\calC_H$ and $\calI_H(t_0)$.}
By \Cref{lem:single}\ref{it:s2}--\ref{it:s3} and \Cref{lem:extremal},
\[
\begin{aligned}
  \calC_H &\le \lambda+\int_\lambda^\infty q^{-2}\,dq
            =\lambda+\frac1\lambda<\frac{11}3,\\
  \calI_H(t_0) &\le \lambda t_0+\int_\lambda^\infty 3q^{-2}\,dq
            =\lambda t_0+\frac3\lambda<4t_0.
\end{aligned}
\]
The last inequalities use $3.3<\lambda<10/3$ and $t_0>15/11$, which give
$1/\lambda<1/3$ and $3/\lambda<10/11<2t_0/3$.

\emph{Arbitrary intervals.} The function $\Lambda$ is convex and nonincreasing,
so by \Cref{lem:single}\ref{it:s1}, Jensen's inequality and the capacity constraint,
\[
  \calI_H(t)\le\sum_e w_e\,\E[\Lambda(2\log_+\rho_e-t)]
  \le\int_0^\infty\Lambda(2\log_+q-t)\,dq.
\]
By~\eqref{eq:ideal} with $\beta=2$ and $r=e^{t/2}$, the same integral with
$\log q$ in place of $\log_+q$ equals $4e^{t/2}$. For $0<q<1$, replacing
$\log q$ by $\log_+q$ reduces the integrand by $-2\log q$, since $\Lambda$
is affine on $(-\infty,0]$. The saving is therefore
$\int_0^1(-2\log q)\,dq=2$, giving $\calI_H(t)\le4e^{t/2}-2$. \qed

\section{Sums of independent Bernoulli variables}\label[appendix]{app:prob}

\begin{proof}[Proof of \Cref{lem:bernoulli}]
\ref{it:trunc} We have $\E[N\ind{N\le j}]=\sum_i\Pr(Y_i=1,\,N-Y_i\le j-1)=\sum_ip_i\Pr(N-Y_i<j)$, and
$N-Y_i\le N$.

\ref{it:adj} The case $\nu=0$ is trivial. For $\nu>0$ we use induction on $j$. Fix $i$ and let $R=N-Y_i$. If $j=1$, then
$\pi_0\le\Pr(R=0)$. If $j\ge2$, then $\E[R]\ge(j-1)\nu$, and the induction hypothesis for $R$ and $j-1$ gives
$\nu\Pr(R=j-2)\le[1+(j-2)(1-\nu)]\Pr(R=j-1)$. Therefore
\begin{align*}
  \pi_{j-1}&=(1-p_i)\Pr(R=j-1)+p_i\Pr(R=j-2)\\
  &\le\Bigl[1+\frac{p_i}\nu(j-1)(1-\nu)\Bigr]\Pr(R=j-1)\le[1+(j-1)(1-\nu)]\Pr(R=j-1).
\end{align*}
The resulting bound holds for all $j\ge1$. We multiply it by $p_i$ and sum over $i$. Since $\sum_ip_i\Pr(N-Y_i=j-1)=j\pi_j$, we get
$\E[N]\cdot\pi_{j-1}\le[1+(j-1)(1-\nu)]\,j\,\pi_j$, and the claim follows from $\E[N]\ge j\nu$.

\ref{it:pois} Decreasing some of the $p_i$ increases $\Pr(N<r)$, so we may assume $\E[N]=rz$. Replace one variable of mean $p$ by two
independent variables of mean $p/2$, and let $R$ be the sum of the other variables. The probability $\Pr(N<r)$ changes by
\[
  \frac{p^2}4\bigl(\Pr(R=r-1)-\Pr(R=r-2)\bigr)\ge0,
\]
where the inequality is part~\ref{it:adj} with $\nu=1$ and $j=r-1$, using $\E[R]\ge rz-1\ge r-1$. Repeating this splitting in rounds for all variables, the
distribution of the sum converges to $\Pois(rz)$. Hence $\Pr(N<r)\le\Pr(\Pois(rz)<r)$.

Let $\Upsilon\sim\Pois(r)$. For $0\le j<r$,
\[
  \frac{\Pr(\Upsilon=r-1-j)}{\Pr(\Upsilon=r+j)}=\prod_{i=-j}^j\frac{r+i}r\le1,
\]
because $(r-i)(r+i)\le r^2$. Summing over $j$ gives $\Pr(\Upsilon<r)\le\Pr(\Upsilon\ge r)$, so $\Pr(\Upsilon<r)\le\frac12$. Finally, for $0\le j\le r-1$,
\[
  \frac{\Pr(\Pois(rz)=j)}{\Pr(\Upsilon=j)}=z^je^{-r(z-1)}\le z^{r-1}e^{-r(z-1)}=ze^{-2(z-1)}\bigl(ze^{-(z-1)}\bigr)^{r-2}\le ze^{-2(z-1)} .
\]
Summing over $j$ proves the claim.
\end{proof}

\section{The integrality gap}\label[appendix]{app:gap}

Bansal, Gupta and Krishnaswamy~\cite[Section~7]{BGK10} noted that
the knapsack-cover relaxation has integrality gap four for MSSC
and asked how large the gap can be for GMSSC. By \Cref{thm:main},
allowing arbitrary covering requirements does not increase the gap.
For completeness, we give a short proof of the lower bound for MSSC.

We adapt the hardness construction of Feige, Lov\'asz and
Tetali~\cite{FLT04}. Let $r\ge 2$ be an integer and let $m>r$ be
a multiple of $r$. Take $k$ disjoint copies of the complete
$(m/r)$-uniform hypergraph on $m$ vertices. In copy $i$, all
hyperedges have equal weight and their total weight is $i^{-2}$.
All covering requirements are one.

To bound the LP value, we follow the preemptive schedule of
Bansal et al.~\cite[Section~8]{BBFT21}. We assign a fraction $1/m$ of each
vertex in copy $i$ to each of the slots $(i-1)r+1,\ldots,ir$.
We distribute the remaining mass of each vertex uniformly over
the last $k(m-r)$ slots. Each hyperedge in copy $i$ receives
mass $1/r$ per slot in its block, so it is fully covered by the
end of slot $ir$. Thus the optimal LP value satisfies
$\LP^*\le\sum_{i=1}^k i^{-2}\cdot ir=rH_k$, where
$H_s=\sum_{j=1}^s 1/j$.

To lower-bound the cost of an integral solution, fix an ordering
$\sigma$ and let $g_t$ be the total weight of
the hyperedges first covered at position $t$. The key observation
is that the multiset of values $g_t$ is independent of $\sigma$.
Indeed, if the vertex at position $t$ is the $j$-th vertex of
copy $i$ to appear, it covers one new hyperedge for each choice
of $m/r-1$ vertices among the $m-j$ remaining in that copy. Thus
$g_t=i^{-2}p_j$, where
\[
  p_j=\frac{\binom{m-j}{m/r-1}}{\binom{m}{m/r}}.
\]
Summing $\sqrt{g_t}$ over all copies and applying Cauchy--Schwarz
to $\sqrt{g_t}=\sqrt{t g_t}/\sqrt{t}$, we get
\[
  H_k^2\left(\sum_{j=1}^m\sqrt{p_j}\right)^2
  = \left(\sum_{t=1}^{km}\sqrt{g_t}\right)^2
  \le H_{km}\sum_{t=1}^{km}t g_t
  = H_{km}\cost(\sigma).
\]
Since this holds for every ordering, we obtain
\[
  \frac{\OPT}{\LP^*}
  \ge \frac{H_k}{rH_{km}}
      \left(\sum_{j=1}^m\sqrt{p_j}\right)^2.
\]

First let $k\to\infty$ with $m$ fixed, so that $H_k/H_{km}\to 1$.
Next, fix $J$ and retain only the first $J$ terms in the sum.
Since $p_1=1/r$ and $p_{j+1}/p_j=1-(m/r-1)/(m-j)$ whenever
$p_j>0$, each of these $p_j$ tends to $\frac1r(1-\frac1r)^{j-1}$
as $m\to\infty$ through multiples of $r$. Letting $J\to\infty$,
we conclude that the integrality gap is at least
\[
  \frac1{r^2}
  \left(\sum_{j=0}^{\infty}(1-1/r)^{j/2}\right)^2
  = \left(1+\sqrt{1-1/r}\right)^2.
\]
Letting $r\to\infty$ gives the lower bound of four.